\documentclass[12pt]{article}

\usepackage[utf8]{inputenc}
\usepackage[T1]{fontenc}
\usepackage{amsmath,amssymb,amsfonts}
\usepackage{graphicx}
\usepackage{caption}
\usepackage{subcaption}
\usepackage{authblk}
\usepackage{geometry}
\usepackage{hyperref}
\usepackage{xcolor}
\usepackage{booktabs}
\usepackage{mhchem}
\usepackage{orcidlink}
\usepackage{lmodern}
\usepackage{setspace}
\usepackage{url}
\usepackage{float}
\usepackage{multirow}
\usepackage{tikz}
\usetikzlibrary{arrows.meta,positioning,fit,backgrounds}
\usepackage{placeins}
\hypersetup{hidelinks}

\usepackage{algorithm}
\usepackage{algpseudocode}
\algrenewcommand\algorithmicindent{1.0em}

\usepackage[numbers,sort&compress]{natbib}


\title{Flow-induced crystallization and molecular-weight fractionation in elongational flow of an entangled polydisperse polyethylene melt}

\author[1]{Elyar Tourani\orcidlink{0009-0003-5181-6835}}
\author[1]{M. Hadi Nafar Sefiddashti\orcidlink{0000-0003-2346-6797}}
\author[1]{Brian J. Edwards\orcidlink{0000-0002-2378-5627}\thanks{Email: \texttt{bje@utk.edu}}}
\author[1]{Bamin Khomami\orcidlink{0000-0002-0091-2312}\thanks{Email: \texttt{bkhomami@utk.edu}}}
\affil[1]{Materials Research and Innovation Laboratory, Department of Chemical and Biomolecular Engineering, University of Tennessee, Knoxville, TN 37996, USA}
\date{}

\begin{document}
\maketitle
\vspace{-1.25em}
\begin{abstract}
Flow-induced crystallization in polydisperse polymer melts couples molecular-weight-dependent chain deformation to crystalline ordering, yet the underlying physics governing chain selection into nascent crystalline domains remains unresolved. Using united-atom nonequilibrium molecular dynamics simulations, we investigated an entangled polydisperse polyethylene melt subjected to an isothermal planar elongational flow above its equilibrium melting temperature over the range $1 \le De \le 60$, where $De=\dot{\varepsilon}\tau_R$. The molecular-weight dependence of crystallization onset weakened with increasing flow strength, accompanied by a progressive reduction in molecular-weight selectivity within early crystalline domains. The enrichment of the longest-chain population relative to its bulk melt fraction decreased from 2.70 at $De=3$ to 1.05 at $De=60$. The original GO-polySTRAND model reproduced this trend, but systematically underestimated the incorporation of the longest chains and overestimated that of intermediate-molecular-weight populations. Allowing the coupling coefficient associated with the second-order Kuhn-segment orientation, $P_{2,K}$, to vary with molecular weight improved agreement with the simulation results, although discrepancies remained. Incorporating the fourth- and sixth-order Kuhn-segment orientational moments, $P_{4,K}$ and $P_{6,K}$, further improved the predictions while retaining a single coupling coefficient across all molecular-weight populations and flow strengths. These results demonstrate that higher-order chain orientation significantly improves the description of molecular-weight selectivity during flow-induced crystallization, although the present orientational framework does not yet fully capture the resulting crystalline-domain composition.
\end{abstract}

\section{Introduction}
\label{sec:introduction}
Flow can significantly alter the crystallization pathway of semicrystalline polymer melts. Experimental and computational studies have demonstrated that sufficiently strong deformation accelerates nucleation, generates highly oriented precursor states, and produces anisotropic crystalline morphologies that differ fundamentally from those formed under quiescent conditions \cite{nafar2020flow,nafar2020thermodynamically,nafar2023atomistic,nicholson2016molecular,zhang2020effect,sliozberg2018ordering,theodorou2025shape}. In experiments, these flow-induced structures frequently evolve into shish-kebab morphologies, in which an axially oriented shish provides a template for subsequent lamellar growth \cite{yang2004shear,zuo2006thermal,kimata2007molecular,balzano2008crystallization}. Molecular simulations of polyethylene (PE) and related model systems have attributed this altered crystallization pathway to chain stretching, orientational ordering, flow-induced disentanglement, and flow-dependent modifications of nucleation kinetics and free-energy barriers \cite{hadi2018JCP_CST_PEF,nafar2018configurational,nicholson2016molecular,zhang2019metastable,zhang2020effect}. Despite these advances, the mechanisms that govern molecular selection into nascent crystalline domains are incompletely understood. In particular, the manner in which molecular-weight-dependent deformation and orientational ordering influence incorporation into the earliest flow-induced crystalline structures remains unresolved. 

A substantial body of experimental evidence indicates that the high-molecular-weight tail of the molecular-weight distribution (MWD) plays a disproportionately important role in the formation and persistence of flow-induced ordered structures. Scattering and rheo-optical measurements in PE blends have shown that even small concentrations of high-molecular-weight species strongly influence the development, stability and persistence of flow-induced oriented structures \cite{McHugh:1987,yang2004shear,zuo2006thermal,ogino2006effects}. Similarly, experiments in isotactic polypropylene demonstrated that shear-induced oriented crystallization depends cooperatively on the presence and intermolecular interactions of the longest chains within the molecular-weight distribution \cite{seki2002shear}. More recently, rheological and optical measurements in highly polydisperse high-density PE, interpreted using a molecular-weight-resolved stretched-chain fraction model, linked deformation of the high-molecular-weight tail directly to the emergence of flow-induced nematic order \cite{bhadu2026flow}. Together, these studies indicate that the longest molecular-weight fractions play a central role in establishing the orientational order that precedes flow-induced crystallization. 

However, the apparent importance of long chains during precursor formation does not necessarily imply their preferential incorporation into the final crystalline material. Kimata et al.~\cite{kimata2007molecular} reported that the longest chains were not enriched within experimentally measured shish structures in relation to their concentration in the bulk melt, suggesting instead that they facilitate the incorporation of neighboring molecules. Similarly, Balzano et al.~\cite{balzano2008crystallization} identified metastable needle-shaped precursors with limited or undetectable crystallinity in bimodal PE and demonstrated that the dissolution time of the smaller precursors was closely related to the relaxation dynamics of the longest chains. These observations highlight an important distinction between molecular populations that establish an initial ordered environment and those that are ultimately incorporated into the crystalline region during crystal growth. Elucidating the distinction between these two populations is therefore central to understanding molecular selection during flow-induced crystallization. 

Molecular simulations of molecular-weight-heterogeneous melts provide a more direct view of this distinction. Using a combination of atomistic molecular dynamics and mean-field theory, Zhang and Larson~\cite{zhang2018tension} demonstrated that differences in chain tension between long and short molecules, together with nematic interactions, can drive molecular-weight-dependent segregation in bidisperse PE melts. In particular, segregation was not always monotonic with increasing flow strength. When shorter chains also became strongly stretched, the orientational contrast between molecular-weight populations diminished, thereby reducing the driving force for segregation. Zhao et al.~investigated PE systems with varying MWDs subjected to uniaxial stretching and cooling and described shish-kebab formation as a multistage process involving locally ordered trans-rich precursors, shish nuclei, and ultimately lamellar crystallites \cite{zhao2019shishkebab}. Broader MWDs accelerated shish formation and crystallization under the conditions considered, while the final extent of crystallization remained similar. Their analysis also revealed stage-dependent participation of long and short chains and corresponding differences in lamellar morphology. 

More recently, Wen et al.~\cite{wen2024catalyticeffect} examined PE blends containing long and short chains subjected to simultaneous stretching and cooling. Enhanced orientation of short-chain segments adjacent to long chains was observed and attributed to favorable intermolecular interactions and entanglement-mediated coupling. Although the resulting crystalline compositions were approximately consistent with the compositions of the blend during the early stages of crystallization, the reported correlations do not independently establish the causal contributions of these mechanisms. Moreover, because stretching and cooling occurred simultaneously, the extent to which the enhanced short-chain orientation would persist under isothermal flow, rather than relax prior to incorporation into crystalline domains, remains unresolved. 

Parallel developments in molecular simulation and theory have established direct connections between flow-induced molecular deformation and nucleation. Molecular simulations have further connected the development of oriented structures under extensional flow to the coexistence of stretched and coiled chain conformations \cite{DukovskiMuthukumar2003,Muthukumar2003}, while rheological models have distinguished the roles of chain orientation and stretching in flow-induced nucleation \cite{vanMeerveldPeters2004,SteenbakkersPeters2011}. Using nonequilibrium molecular dynamics simulations of a monodisperse \ce{C150H302} melt under shear and extensional flow, Nicholson et al.~\cite{nicholson2019assessment} compared several flow-enhanced nucleation descriptors and found that Kuhn-segment conformational measures, particularly nematic orientation, predicted nucleation rates more accurately than descriptors based on whole-chain conformation. However, second-order nematic orientation does not uniquely characterize the angular distribution of Kuhn segments \cite{deGennes1993,Andersson1980,Labarthet2000}. 

The Graham-Olmsted (GO) model provided a complementary mesoscopic framework, coupling a nonlinear tube description of the deformed amorphous melt with kinetic Monte Carlo simulations of anisotropic nucleus formation and growth \cite{graham2009GO,jolley2013flow}. Building on this framework, the polySTRAND model introduced a computationally efficient thermodynamic description of flow-induced nucleation that explicitly accounts for polydispersity \cite{read2020polystrand}. In polySTRAND, each molecular-weight species experiences a flow-induced free-energy reduction determined by its Kuhn-segment nematic order. Consequently, the original formulation assumes that the thermodynamic driving force for molecular selection is determined entirely by second-order Kuhn-segment orientation and does not explicitly account for higher-order features of the Kuhn-segment angular distribution. Nevertheless, minimization of the nucleus free energy predicts preferential enrichment of the most highly oriented molecular-weight populations relative to their bulk melt concentrations. 

Anwar and Graham~\cite{anwar2021direct} tested this prediction directly using united-atom molecular dynamics simulations of united-atom bimodal PE melts subjected to startup shear and subsequently quenched to 380~K. For 50:50 blends containing \ce{C1000} chains and shorter chains ranging from \ce{C125} to \ce{C500}, significant enrichment of the long-chain population was observed for the blend with the highest molecular-weight contrast, from small crystalline embryos to nuclei larger than the estimated critical size. When supplied with the molecular-weight-resolved deformation state measured from the simulations, polySTRAND quantitatively reproduced both the observed nucleus compositions and the nucleation induction times. These results provided direct evidence that flow can selectively bias nucleation toward particular molecular-weight populations in bimodal PE melts. 

Species-resolved approaches have since been extended to processing-scale predictions of flow-induced nucleation \cite{grant2025computational}. Nevertheless, it remains unclear whether the composition of nascent crystalline domains in a broadly polydisperse melt can be explained solely by the instantaneous molecular-weight-dependent orientational state. As flow strength increases, distinct molecular-weight populations may exhibit comparable second-order orientation, while retaining important differences in their underlying conformational and orientational distributions. Consequently, molecular selection into nascent crystalline domains may depend on molecular characteristics that are not fully represented by second-order orientation alone. The extent to which the composition of the crystalline-domain can be predicted from second-order Kuhn-segment orientation, or whether higher-order orientational information is required, remains largely unexplored. 

Our recent study of an entangled, broadly polydisperse PE melt subjected to isothermal planar elongational flow established the molecular deformation landscape prior to flow-induced crystalline ordering \cite{PDCST}. Rather than exhibiting a single coil-stretch transition, the melt displayed a distributed response across the molecular-weight distribution. The longest chains extended at relatively low flow strengths, whereas progressively shorter populations underwent strong deformation only as the flow rate increased. Importantly, molecular-weight-dependent differences persisted even when the instantaneous extension distributions of distinct populations became increasingly similar at high flow strengths. Long chains remained persistently extended, whereas the shortest chains repeatedly stretched, recoiled, and re-extended, demonstrating that comparable instantaneous extension does not necessarily imply comparable molecular configurations. Molecular-weight-dependent intermolecular organization, crystallinity, and a corresponding stress upturn were also observed. Together, these findings demonstrate that distinct molecular-weight populations can exhibit similar instantaneous deformation measures while retaining fundamentally different molecular configurations and intermolecular environments. These observations suggest that descriptors based solely on second-order Kuhn-segment orientation may be insufficient to fully capture the orientational physics governing molecular selection into nascent crystalline domains. 

The primary objective of the present work is to determine how molecular selection into nascent crystalline domains evolves with flow strength and how this selection is manifested in the composition of emerging crystalline domains. Using the same broadly polydisperse PE melt subjected to isothermal planar elongational flow, we characterize the global and molecular-weight-resolved evolution of crystallinity and quantify the molecular-weight composition of crystalline domains relative to both the bulk melt and their surrounding noncrystalline environment. By comparing these results with polySTRAND predictions, we assess whether second-order Kuhn-segment orientation alone is sufficient to explain the observed molecular selection. We further investigate whether incorporation of the fourth- and sixth-order Kuhn-segment orientational moments improves conditional polySTRAND composition predictions while retaining a single coupling coefficient across molecular-weight populations and flow strengths and evaluate the extent to which these higher-order orientational descriptors account for the molecular-weight compositions observed in the NEMD simulations. More broadly, this work evaluates whether the molecular populations that dominate flow-induced orientational ordering are also preferentially incorporated into the first crystalline structures, and thereby clarifies the relationship among molecular deformation, orientational order, and molecular selection during flow-induced crystallization.

\section{Methodology}
\label{sec:methods}

\subsection{Molecular system and planar elongational flow protocol}
\label{sec:methods_md}

The molecular system and the nonequilibrium simulation protocol were the same as in our previous study of the polydisperse polyethylene system \cite{PDCST}.
Polyethylene was represented using the Siepmann--Karaborni-Smit (SKS) united-atom potential
\cite{siepmann1993simulating}, in which the terminal \ce{CH3} groups and the internal \ce{CH2} units are represented as individual interaction sites.
The original rigid covalent bonds of the SKS model were replaced with harmonic bond potentials, following established implementations of the model \cite{moore2000molecular,baig2006rheological,cui1996multiple,
baig2005rheological,ionescu2006structure}.
Nonbonded intra- and intermolecular interactions were described using the
12--6 Lennard--Jones potential.
\begin{equation}
U_{\mathrm{LJ}}(r_{ij})
=
4\epsilon_{ij}
\left[
\left(\frac{\sigma_{ij}}{r_{ij}}\right)^{12}
-
\left(\frac{\sigma_{ij}}{r_{ij}}\right)^6
\right],
\label{eq:LJ}
\end{equation}
where $\epsilon_{ij}$ and $\sigma_{ij}$ denote the energy and length scales of the interaction, respectively.
The united-atom parameters were $\epsilon_{ij}/k_B=47$~K for \ce{CH2} units and $114$~K for \ce{CH3} end groups, with $\sigma_{ij}=3.93$~\AA\ for both species. Cross interactions were defined using the Lorentz--Berthelot mixing rules. Nonbonded interactions between sites separated by at least three covalent bonds are considered and truncated at $2.5\sigma_{ij}$.

The bond stretching energy was represented by
$U_\mathrm{str}(l) = (k_l/2)(l - l_0)^2$, 
with $l_0=1.54$~\AA\ and $k_l/k_B=452{,}900$~K/\AA$^2$. The bond-angle bending energy was
described by
$U_{\mathrm{bend}}(\theta) = (k_\theta/2)(\theta - \theta_0)^2$, 
where $\theta_0=114^\circ$ and $k_\theta/k_B=62{,}500$~K/rad$^2$. 
Torsional interactions were represented as
$U_\mathrm{tor}(\phi) = \sum_{m=0}^3 a_m (\cos \phi)^m$, 
with coefficients $a_0/k_B = 1010$, $a_1/k_B = -2019$, $a_2/k_B = 136.4$ and $a_3/k_B = 3165$~K.
Additional details of the force field are given in Refs.~\cite{siepmann1993simulating,nafar2015individual}.

\begin{figure}[t]
\centering
\includegraphics[width=0.80\textwidth]{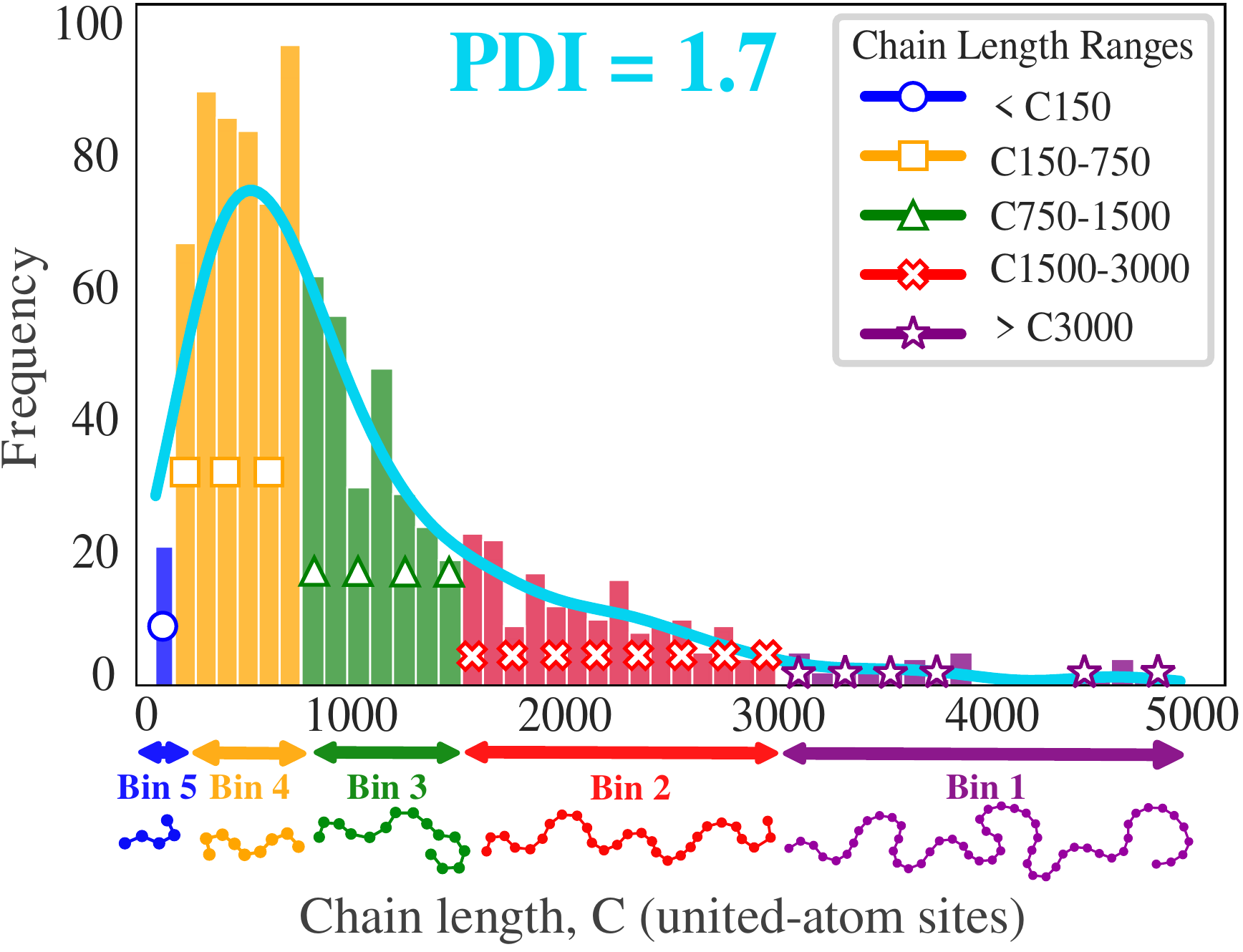}
\caption{Chain length distribution of the polydisperse polyethylene melt ($PDI\simeq1.7$). The five molecular-weight bins are distinguished by color, with schematic chains illustrating the corresponding chain-length ranges. Each united-atom inherits the molecular-weight bin label of its parent chain.}
\label{fig:PDI}
\end{figure}

The simulated melt consisted of 990 linear PE chains sampled from a log-normal molecular weight distribution (MWD), with chain lengths ranging from $N=67$ to 4861 united-atom sites and a mean chain length of approximately $N=1000$. 
The system contained 989,306 united atoms and the polydispersity index was $PDI=M_w/M_n\simeq1.7$.
At $T=450$~K, the initial dimensions of the simulation cell were approximately $571.3\times571.3\times92.0$~\AA$^3$, corresponding to a melt density of $0.766~\mathrm{g\,cm^{-3}}$.
The chains were classified according to the same five population ranges as in the previous study, as illustrated in Fig.~\ref{fig:PDI} and summarized in Table~\ref{tab:chains_bin}.
Each united atom was classified according to the chain to which it belonged (its parent chain).

\begin{table}
\centering
\caption{Molecular-weight bin statistics for the polydisperse polyethylene melt.}
\label{tab:chains_bin}
\setlength{\tabcolsep}{5pt}
\begin{tabular}{|c|l|c|c|c|c|}
\hline
Bin & Chain length, $C$ &
\shortstack{Chain\\count} &
\shortstack{Chain\\fraction (\%)} &
\shortstack{United-atom\\count} &
\shortstack{United-atom\\fraction (\%)} \\
\hline
1 & $C \geq 3000$        & 34  & 3.4  & 126,959 & 12.8 \\
\hline
2 & $1500 \leq C < 3000$ & 170 & 17.2 & 350,064 & 35.4 \\
\hline
3 & $750 \leq C < 1500$  & 268 & 27.1 & 280,433 & 28.3 \\
\hline
4 & $150 \leq C < 750$   & 497 & 50.2 & 229,332 & 23.2 \\
\hline
5 & $C < 150$            & 21  & 2.1  & 2,518   & 0.3  \\
\hline
  & Total & 990 & 100 & 989,306 & 100 \\
\hline
\end{tabular}
\end{table}

Nonequilibrium molecular dynamics (NEMD) simulations were conducted using LAMMPS \cite{plimpton1995fast,thompson2022lammps} in the NPT ensemble. The equations of motion were integrated with the reversible reference system propagator algorithm (r-RESPA) \cite{tuckerman1992reversible}. Bonded interactions were evaluated with a $1.176$~fs inner time step, while nonbonded interactions were integrated using a $4.70$~fs outer time step. Nos\'e--Hoover dynamics were applied for thermodynamic control \cite{nose1984molecular,hoover1985canonical}. The temperature was maintained at $450$~K throughout the startup flow. The thermostat and barostat relaxation times were set to 100 and 1000 times the outer time step, respectively.

Planar elongational flow was generated using the p-SLLOD equations of motion
\cite{edwards2001reversible,baig2005proper} with Kraynik--Reinelt periodic boundary conditions
\cite{kraynik1992extensional}. The imposed velocity-gradient tensor was
\begin{equation}
    \nabla\mathbf{u}
    =
    \begin{pmatrix}
        \dot{\epsilon} & 0 & 0\\
        0 & -\dot{\epsilon} & 0\\
        0 & 0 & 0
    \end{pmatrix},
    \label{eq:velocity_gradient}
\end{equation}
where $x$, $y$, and $z$ are the extension, compression, and neutral directions, respectively. 
The accumulated Hencky strain was $\epsilon_H=\dot{\epsilon}t$, and Kraynik--Reinelt lattice remapping was performed at Hencky-strain intervals of $\Delta\epsilon_H=0.9624$. The flow strength was characterized by the Deborah number, defined herein as 
\(
De \equiv\dot{\epsilon} \, \tau_R
\), 
where the Rouse time, $\tau_R\simeq235$~ns, was evaluated under quiescent conditions in the preceding study \cite{PDCST}. The results are reported for the simulated deformation rates $De \geq 1$.
At high deformation rates, a small numerical drift of the center of mass of the system was observed during prolonged deformation. To suppress this numerical artifact, the total linear momentum was removed every five outer time steps by subtracting the instantaneous center-of-mass velocity from the particle velocities; this is equivalent to the rigorous center-of-mass scaling thermostat and barostat of Keffer et al. \cite{Keffer:2006, Keffer:2008}.
Each simulation began upon inception of flow and continued to have a Hencky strain value of approximately $\epsilon_H=25$. The onset and extent of crystalline order are time dependent, and measurements are reported at their actual saved strains rather than assuming a steady-state crystalline morphology. 

\subsection{Crystalline-domain identification}
\label{sec:methods_clsuter}

The crystalline united-atom environments were classified using the previously published $C$-index \cite{Cindex}, which combines local configurational entropy $\bar S$~\cite{edwards2021method,nafar2020thermodynamically}, local orientation order $p_2$, and local bond orientation order parameter $q_6$~\cite{Steinhardt1983}. A binary label $c_i(t)$ equals unity for a site $i$ if it is classified as crystalline by the $C$-index and zero otherwise.
The global crystalline fraction and the crystalline fraction within the chain-length population $b$ are
\begin{equation}
    X_c(t)=\frac{1}{N_{\mathrm{tot}}}\sum_{i=1}^{N_{\mathrm{tot}}}c_i(t),
    \qquad
    X_{c,b}(t)=\frac{1}{N_b}\sum_{i\in b}c_i(t),
    \label{eq:Xc_global_bin}
\end{equation}
where $N_b$ is the total number of united-atom sites belonging to the population $b$, crystalline or not. The fraction of all crystalline sites contributed by that population is
\begin{equation}
 F_b^{C}(t)=\frac{\sum_{i\in b}c_i(t)}{\sum_i c_i(t)},
 \qquad \sum_bF_b^{C}(t)=1,
 \label{eq:crystal_composition}
\end{equation}
for configurations with at least one crystalline site. 
The identity $X_c=\sum_b(N_b/N_{\mathrm{tot}})X_{c,b}$ was used as a consistency check. Both $X_c$ and $X_{c,b}$ are dimensionless fractions in Eq.~\eqref{eq:Xc_global_bin}; figures labeled in percent display $100X_c$ and $100X_{c,b}$. 

For domain identification and temporal evolution of domains, sites classified as crystalline by the \(C\)-index were partitioned into spatially connected crystalline domains using ClusTEK, a previously developed clustering algorithm \cite{ClusTEK}. ClusTEK maps the atomic structural field onto a three-dimensional grid, applies diffusion imputation to stabilize the discretized field, and identifies spatial domains using origin-constrained connected-component analysis. The grid spacing, diffusion parameters, and minimum retained component size were fixed in all $De$; their values and sensitivity tests were reported in the previous study \cite{ClusTEK,PDCST}.
Periodicity was defined by the instantaneous triclinic simulation-cell matrix, which was used to account for periodic images and Kraynik--Reinelt remapping. 
The identity of the site, the chain index, the component sizes, and the five population-specific site counts were retained.
The qualitative trends reported in this work are independent of the specific clustering methodology. The ClusTEK clustering framework was adopted because previous benchmark studies demonstrated its robustness and computational efficiency \cite{ClusTEK}.

\subsection{Molecular-weight composition and comparison with polySTRAND}
\label{sec:methods_polystrand}

We examined molecular-weight selectivity in the crystalline domains during the early stages of crystallization. The primary analysis included domains containing crystalline sites $60\leq n_d\leq150$, where $n_d$ is the size of the domain $d$, from configurations with a global crystalline fraction $X_c\leq0.05$. These criteria limit the contribution of extensive crystal growth and define an operational early-domain ensemble rather than a critical nucleus size. The sensitivity to the selection criteria was examined by increasing the upper domain-size limit to 250 and 500 sites and the global crystalline-fraction cutoff to $X_c\leq0.10$, as shown in Figs.~S5 and S6 of the Supporting Information.

Each selected domain in a saved configuration was treated as one observation. Let $n_{b,d}$ denote the number of crystalline sites that belong to the molecular-weight population $b$ in the domain $d$. The fraction of selected crystalline-domain sites that belong to the population $b$ is
\begin{equation}
    f_b^{\mathrm{dom}}(De) = {\sum_d n_{b,d}}/{\sum_d n_d}~,
    \label{eq:pooled_domain_composition}
\end{equation}
where the sums extend over all observations in the selected domain at the specified $De$. This definition weights each domain observation by its crystalline-site count. The corresponding fraction in the bulk melt is $f_b^{\mathrm{bulk}}=N_b/N_{\mathrm{tot}}$, where $N_b$ is the total number of sites belonging to the population $b$. The enrichment measured from the NEMD simulation data is then
\begin{equation}
    E_b^{\mathrm{bulk,MD}}
    =\frac{f_b^{\mathrm{dom}}}{f_b^{\mathrm{bulk}}}~,
    \label{eq:bulk_enrichment}
\end{equation}
where values above and below unity indicate enrichment and depletion relative to the bulk melt, respectively. Unlike the population-specific crystalline fraction $X_{c,b}$ defined in Eq.~\eqref{eq:Xc_global_bin}, $f_b^{\mathrm{dom}}$ measures the contribution of the population $b$ to the crystalline domains.

The deformation input to polySTRAND is the nematic order of the Kuhn-segment of the noncrystalline melt, evaluated separately for each molecular-weight population \cite{read2020polystrand}. 
Kuhn-scale orientations were calculated from non-overlapping backbone vectors spanning successive covalent bonds $m_K$. For the SKS polyethylene model, the Kuhn-scale segment length was previously estimated as 12 consecutive united-atom sites, corresponding to 11 backbone bonds \cite{eventAligned2026}. The unit vector $\widehat{\mathbf u}_{K,j}$ was defined along the end-to-end direction of the segment $j$. For the primary analysis, only segments whose entire backbone consisted of noncrystalline sites were included. For population $b$, the alignment tensor and the corresponding nematic order parameter were
\begin{equation}
    \mathbf Q_{K,b}^{\mathrm{melt}}
    =\frac{1}{N_{K,b}^{\mathrm{melt}}}
    \sum_{j=1}^{N_{K,b}^{\mathrm{melt}}}
    \left(
    \frac{3}{2}\widehat{\mathbf u}_{K,j}
    \widehat{\mathbf u}_{K,j}^{\mathrm T}
    -\frac{1}{2}\mathbf I
    \right),
    \qquad
    P_{2,K,b}^{\mathrm{melt}}
    =\lambda_{\max}\left(\mathbf Q_{K,b}^{\mathrm{melt}}\right),
    \label{eq:kuhn_P2_methods}
\end{equation}
where $N_{K,b}^{\mathrm{melt}}$ is the number of eligible segments in population $b$, and $\lambda_{\max}$ denotes the highest eigenvalue. The order parameters were evaluated at each saved configuration contributing selected crystalline-domain observations, thereby providing the contemporaneous deformation state of the noncrystalline melt for the polySTRAND comparison. Their strain-resolved evolution is presented in Fig.~S3 of the Supporting Information.

To characterize orientational information beyond the second moment, we calculated fourth- and sixth-order Kuhn-segment orientational parameters from the same noncrystalline segments used for $P_{2,K,b}^{\mathrm{melt}}$:
\begin{equation}
P_{\ell,K,b}^{\mathrm{melt}}(t)
=\frac{1}{N_{K,b}^{\mathrm{melt}}(t)}
\sum_{j=1}^{N_{K,b}^{\mathrm{melt}}(t)}
P_{\ell}\!\left(\widehat{\mathbf u}_{K,j}\cdot\widehat{\mathbf n}_{K,b}\right),
\qquad \ell=4,6~,
\label{eq:fic_higher_moments}
\end{equation}
where $\widehat{\mathbf n}_{K,b}$ is the principal eigenvector of $\mathbf Q_{K,b}^{\mathrm{melt}}$ in the corresponding configuration, and $P_\ell(x)$ denotes the Legendre polynomial,
\begin{equation}
\begin{aligned}
P_4(x)&=\tfrac18(35x^4-30x^2+3)~,\\
P_6(x)&=\tfrac1{16}(231x^6-315x^4+105x^2-5)~,
\end{aligned}
\label{eq:fic_legendre_polynomials}
\end{equation}
where $x=\widehat{\mathbf u}_{K,j}\cdot\widehat{\mathbf n}_{K,b}$
is the cosine of the angle between the Kuhn segment and the principal eigenvector for the population.
All three moments were evaluated using the same 11-bond Kuhn-segment construction and population-specific principal director. These orientational moments are distinct from the local bond-orientational parameter $q_6$ entering the $C$-index crystalline classification.

We used the Graham--Olmsted (GO) version of polySTRAND, hereafter referred to as GO-polySTRAND, to calculate the molecular-weight composition expected from the instantaneous orientation of the melt \cite{read2020polystrand,anwar2021direct}. 
The alternative formulation, smooth-polySTRAND, additionally accounts for the local depletion of the available chain populations and the variations in the lengths of the crystalline stems. Because our analysis focuses on the conditional molecular-weight composition of selected early crystalline domains rather than independently predicting nucleation rates or subsequent crystal growth, GO-polySTRAND allows us to isolate the contribution of melt orientation without introducing these additional effects.
The model represents an ordered structure in terms of crystalline sites (monomers, in the original model terminology) and chain stems. For each crystalline domain in a simulation, a stem was operationally counted as a maximum number of consecutive crystalline sites belonging to the same chain within a crystalline domain. If $s_d$ is the number of these runs, the measured stem-to-site ratio was $q_d=s_d/n_d$. Thus, $q_d$ was supplied from the observed domain. 

For population $b$, the melt reservoir fraction was $\phi_b=f_b^{\mathrm{bulk}}$, and the dimensionless flow-induced free-energy contribution was $\Delta f_b=\Gamma P_{2,K,b}^{\mathrm{melt}}$, where $\Gamma$ is the orientation coupling parameter. At fixed $q_d$, GO-polySTRAND gives the fractions of stems, $w_{b,d}$, and crystalline sites, $v_{b,d}$, as \cite{read2020polystrand,anwar2021direct}
\begin{equation}
\begin{aligned}
 w_{b,d}&=\frac{B_d\phi_b e^{\Delta f_b}}{1-A_de^{\Delta f_b}}~,\\
 v_{b,d}&=\frac{B_dq_d\phi_b e^{\Delta f_b}}{\left(1-A_de^{\Delta f_b}\right)^2}~,\\
 \sum_b w_{b,d}&=\sum_b v_{b,d}=1~,
\end{aligned}
\label{eq:polystrand_go_composition}
\end{equation}
where the normalization parameters $A_d$ and $B_d$ were determined numerically for each observation of the domain. The site fraction $v_{b,d}$, not the stem fraction $w_{b,d}$, was compared with the  corresponding site composition of the NEMD simulations (also referred to as an MD site). The predicted fractions were evaluated separately for each domain observation before using the same site-weighted grouping as in Eq.~\eqref{eq:pooled_domain_composition}: $f_b^{\mathrm{polySTRAND}}=\sum_dn_dv_{b,d}/\sum_dn_d$. The predicted corresponding bulk-reference enrichment was $E_b^{\mathrm{bulk,polySTRAND}}=f_b^{\mathrm{polySTRAND}}/f_b^{\mathrm{bulk}}$.

The agreement between the composition of the NEMD domain and the prediction of GO-polySTRAND was quantified using the composition distance,
\begin{equation}
    D_{\mathrm{comp}}(De;\Gamma)
    =\frac{1}{2}\sum_{b=1}^{5}
    \left|f_b^{\mathrm{dom}}(De)-f_b^{\mathrm{polySTRAND}}(De;\Gamma)\right|~.
    \label{eq:composition_distance_methods}
\end{equation}
A single coupling parameter, $\Gamma_{\mathrm{common}}\simeq1.72$, was obtained by minimizing the mean $D_{\mathrm{comp}}$ on $De=3$, 6, 9, 15, 30, and 60, with the same weight assigned to each flow strength. This parameter was used throughout the comparison rather than fitting an independent value at each $De$. The calibration objective, independently optimized parameters, and transfer diagnostics of leave-one $De$-out are presented in Appendix~\ref{app:gamma_P2P4P6}. The sensitivity of the fitted common parameter to the domain-size and crystallinity limits is examined in Fig.~S7. The effect of the site-pooled definition is assessed in Fig.~S4.

To examine the molecular-weight-dependent orientation coupling, we also considered $\Delta f_b=\Gamma_b P_{2,K,b}^{\mathrm{melt}}$ with $\boldsymbol{\Gamma}=(\Gamma_1,\Gamma_2,\Gamma_3,\Gamma_4,\Gamma_4)$. The fifth coefficient was constrained to equal the fourth because the shortest population accounts for only approximately $0.25\%$ of the melt sites, while all five populations were retained in the GO normalization and composition distance. A single parameter vector was fitted across all six $De$ values minimizing the function
\begin{equation}
\mathcal L(\boldsymbol{\Gamma})
=\frac{1}{6}\sum_{De\in{3,6,9,15,30,60}}
D_{\mathrm{comp}}(De;\boldsymbol{\Gamma})
+\frac{\lambda}{5}\sum_{b=1}^{5}
(\Gamma_b-\Gamma_{\mathrm{common}})^2~,
\qquad \lambda=0.01~.
\label{eq:polystrand_M5_objective}
\end{equation}
The second term provides $L_2$ regularization towards $\Gamma_{\mathrm{common}}$, discouraging unnecessary population-dependent deviations. The calibration results for this extension are reported in the Appendix \ref{app:polystrand_M5}.


To assess the influence of higher-order orientational information, we further evaluated single-parameter alternatives to the original $\Delta f_b=\Gamma P_{2,K,b}^{\mathrm{melt}}$: 
\begin{equation}
\Delta f_{b,d}^{(\ell)}
=\Gamma_\ell P_{\ell,K,b}^{\mathrm{melt}}(t_d)~,
\qquad \ell=2,4,6~,
\label{eq:fic_higher_go_coupling}
\end{equation}
where $t_d$ is the simulation time associated with the domain observation $d$. The case $\ell=2$ recovers the original common-coupling formulation. 
Each $\Gamma_\ell$ was fitted independently as a single coefficient shared between all molecular-weight populations and flow conditions by minimizing the variability of the coefficients using
\begin{equation}
\mathcal L_\ell(\Gamma_\ell)
=\frac{1}{6}\sum_{De\in{3,6,9,15,30,60}}
D_{\mathrm{comp}}(De;\Gamma_\ell;\ell)~,
\qquad \ell=2,4,6~,
\label{eq:fic_higher_fit_objective}
\end{equation}
where $D_{\mathrm{comp}}$ denotes the total-variation composition distance defined in Eq.~\eqref{eq:composition_distance_methods}, evaluated using the corresponding orientational coupling $\Gamma_\ell P_{\ell,K,b}^{\mathrm{melt}}$. The same selected domain observations, melt reservoir fractions $\phi_b$, measured stem-to-site ratios $q_d$, GO normalization, and site-weighted composition pooling were used for all three models.

For each formulation, transfer across flow conditions was evaluated by leaving out one $De$ at a time and recalibrating the coefficients using the remaining five conditions. For the population-dependent model, the regularization reference $\Gamma_{\mathrm{common}}$ was also recalibrated using only the training conditions. Because these models use observed domain properties and calibrated coupling coefficients, the comparisons refer to a conditional molecular-weight composition rather than independent predictions of nucleation barriers or induction times.

To distinguish preferential incorporation of crystals from the molecular-weight composition of the surrounding melt, we also calculated the population fractions $f_b^{\mathrm{shell}}$ using noncrystalline sites within $3\sigma_{ij}$ of each selected domain. Each site was counted at most once per domain shell and the shell compositions were pooled over the selected domain observations. The enrichment relative to this local reference was defined as
\begin{equation}
    E_b^{\mathrm{local,MD}}(De)
    =\frac{f_b^{\mathrm{dom}}(De)}{f_b^{\mathrm{shell}}(De)}~.
    \label{eq:local_enrichment_methods}
\end{equation}
The local enrichment provides an additional comparison for the MD results, while the overall melt composition remains the reference for the GO-polySTRAND predictions.

\section{Results and Discussion}
\label{sec:results_discussion}

Our previous study of the same polydisperse polyethylene melt established a molecular-weight-dependent coil--stretch transition under planar elongational flow \cite{PDCST}. Longer chains attained persistently stretched conformations at lower flow strengths, whereas successively shorter chains developed sustained extension only as the deformation rate increased. 
Crystalline ordering was also observed under stronger flow.
The present study examines the accompanying development of the crystalline structure during startup. 
We first characterize the overall crystalline fraction, the population of crystalline domains, and the mechanical response, and resolve the crystalline participation of individual molecular-weight populations. We then examine the molecular-weight composition of selected early crystalline domains and compare that composition with orientation-based GO-polySTRAND predictions.

\subsection{Global development of flow-induced crystalline structure}
\label{sec:global_FIC}

\begin{figure}[t]
\centering
\setlength{\tabcolsep}{2pt}
\renewcommand{\arraystretch}{1.0}
\begin{tabular}{ccc}
    \includegraphics[width=0.33\textwidth]{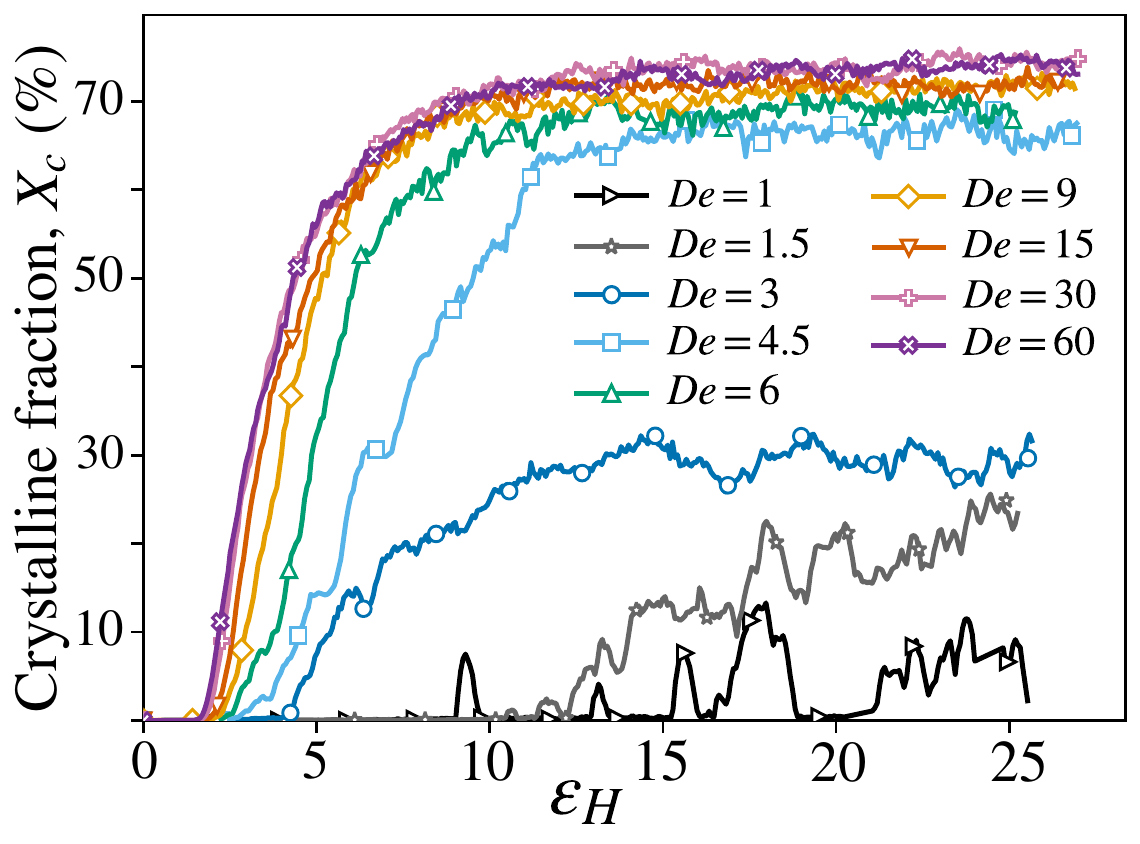}
    &
    \includegraphics[width=0.33\textwidth]{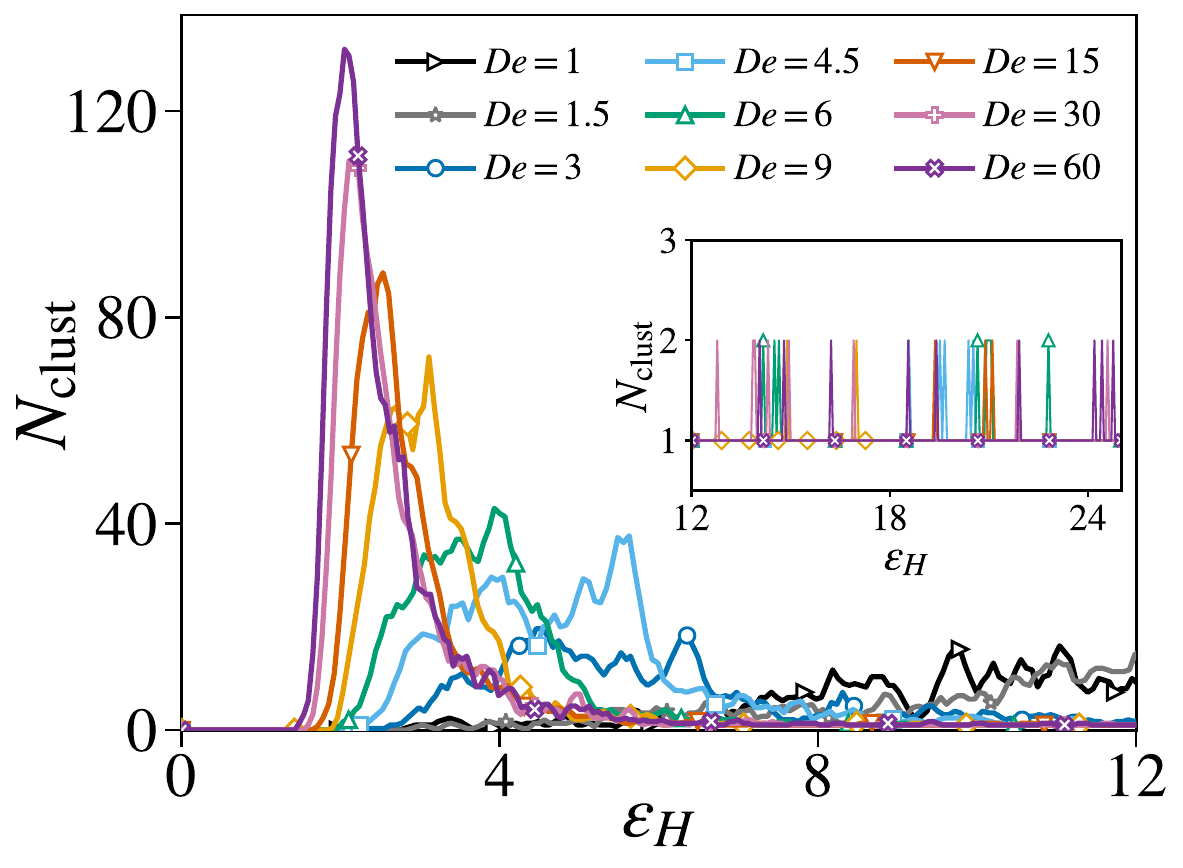}
    &
    \includegraphics[width=0.33\textwidth]{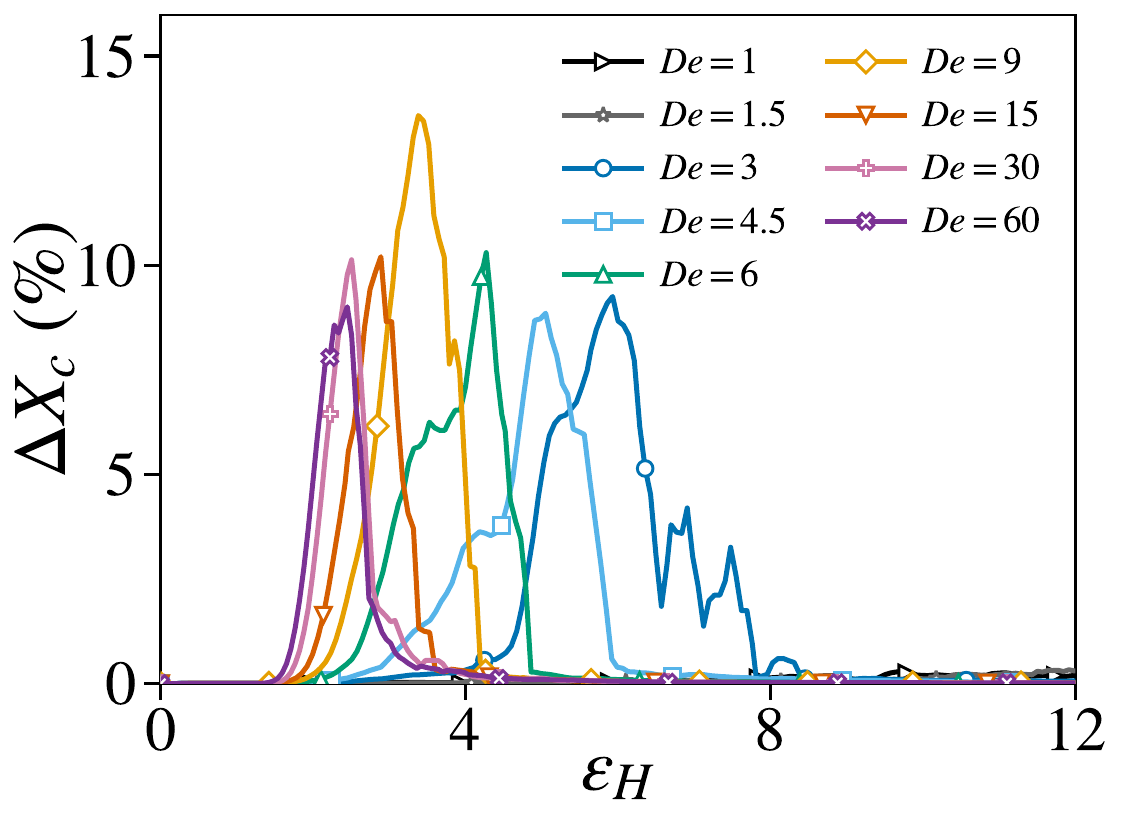}
    \\[-3pt]
    {\small (a)} & {\small (b)} & {(c)\small}
\end{tabular}
\caption{Global development of crystalline structure during startup of planar elongational flow. (a) Overall crystalline fraction, $X_c$. (b) Number of connected crystalline domains, $N_{\mathrm{clust}}$, containing at least 60 crystalline sites; the inset magnifies the late-strain evolution for $De>3$ and the dashed line denotes $N_{\mathrm{clust}}=1$. (c) Crystalline fraction outside the largest connected domain, $\Delta X_c=X_c-X_{c,\max}$, where $X_{c,\max}=N_{\max}/N_{\mathrm{tot}}$. Fractions are displayed as percentages of all system sites. All quantities are shown as functions of Hencky strain, $\varepsilon_H$, for $De=1$, 1.5, 3, 4.5, 6, 9, 15, 30, and 60.}
\label{fig:global_FIC}
\end{figure}

\begin{figure}[!t]
\centering
\setlength{\tabcolsep}{2pt}
\renewcommand{\arraystretch}{1.0}
\begin{tabular}{cc}
    \includegraphics[width=0.47\textwidth]{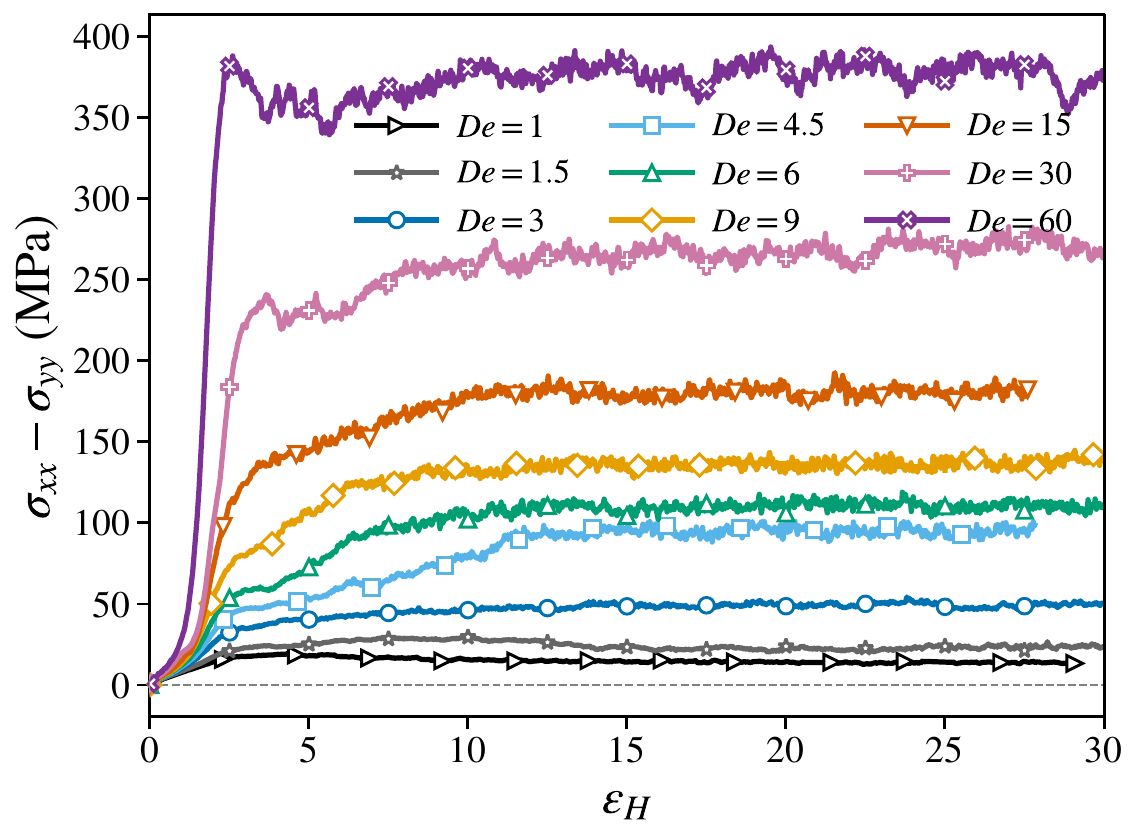}
    &
    \includegraphics[width=0.47\textwidth]{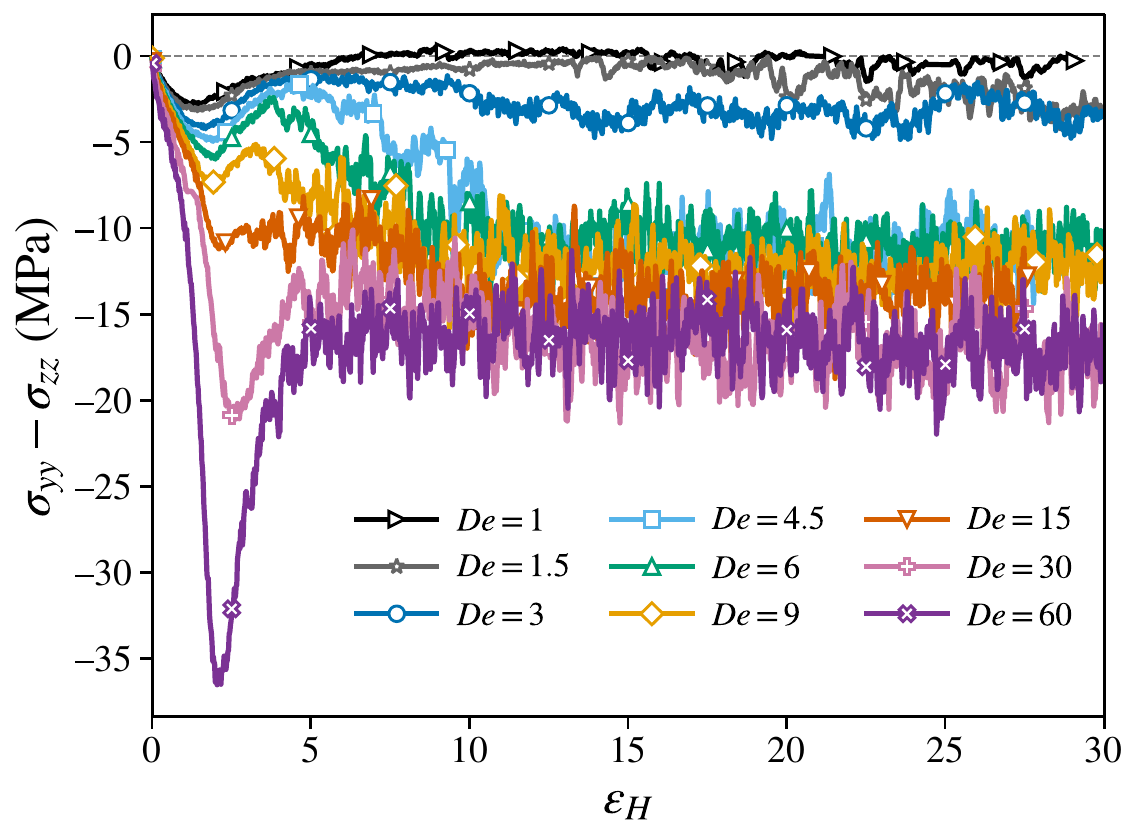}
    \\[-3pt]
    (a)\small & (b)\small
    \\[4pt]

    \includegraphics[width=0.47\textwidth]{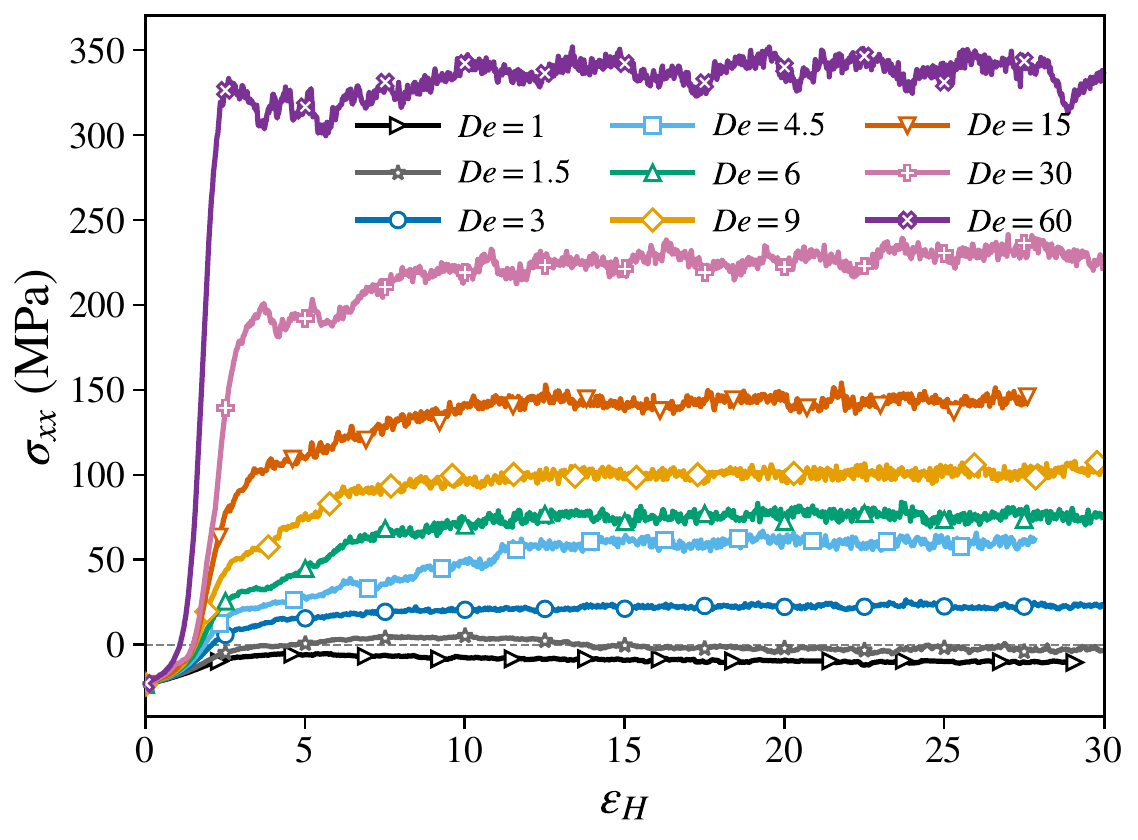}
    &
    \includegraphics[width=0.47\textwidth]{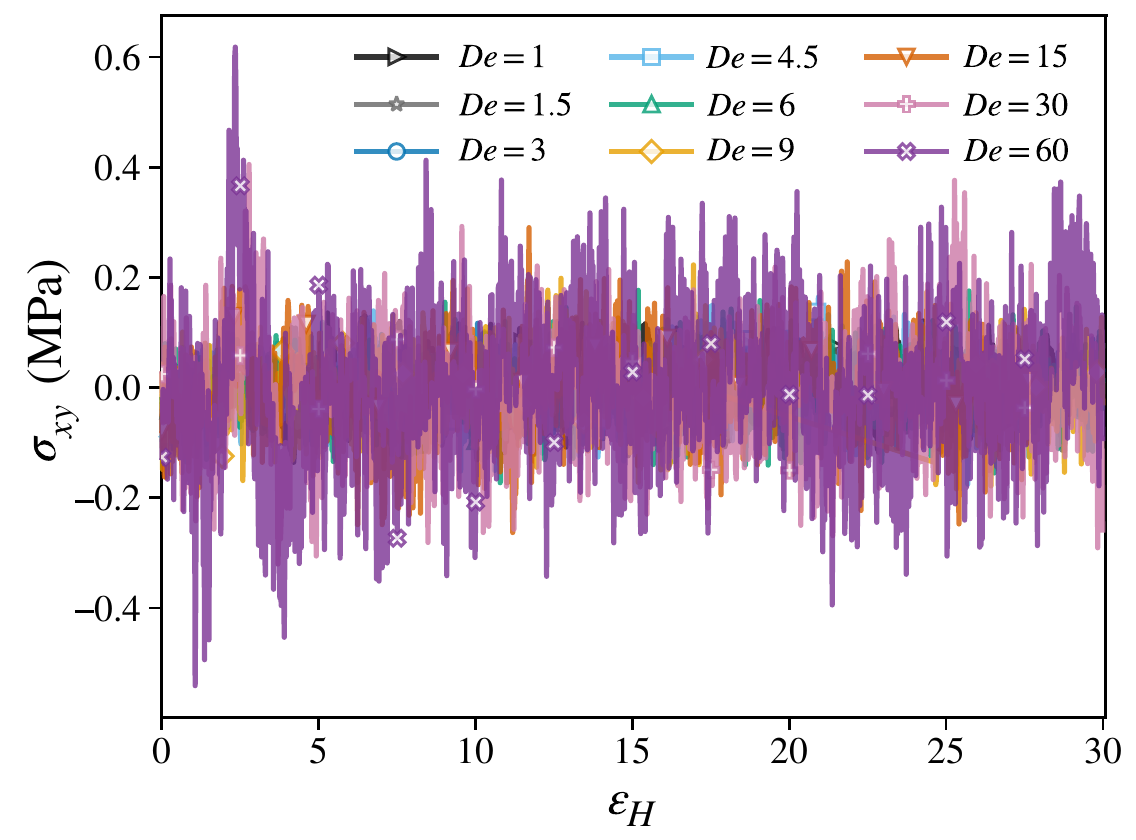}
    \\[-3pt]
    (c)\small & (d)\small
\end{tabular}
\caption{Mechanical response during startup of planar elongational flow. (a) Principal planar extensional stress difference, $\sigma_{xx}-\sigma_{yy}$. (b) Secondary normal-stress difference, $\sigma_{yy}-\sigma_{zz}$. (c) Extension-direction normal stress, $\sigma_{xx}$. (d) Shear stress, $\sigma_{xy}$. All components are shown as functions of Hencky strain, $\varepsilon_H$, for $De=1$, 1.5, 3, 4.5, 6, 9, 15, 30, and 60.}
\label{fig:global_stress}
\end{figure}

Figures~\ref{fig:global_FIC} and ~\ref{fig:global_stress} present the evolution of the structural and stress response of the polydisperse melt during startup of planar elongational flow at various flow strength values, $1\le De\le60$. 
The accumulated Hencky strain, $\varepsilon_H=\dot{\varepsilon}t$, provides a common measure of the imposed deformation. At a given $\varepsilon_H$, the elapsed time is $t=\varepsilon_H\tau_R/De$, where $\tau_R=235.15~\mathrm{ns}$ is the reference relaxation time determined previously for the polydisperse melt \cite{PDCST}. 
Crystalline sites were identified using the binary $C$-index classifier, which combines local configurational entropy, segmental orientation order ($p_2$), and bond orientation order ($q_6$) \cite{Cindex}. This methodology minimizes ambiguities that arise when crystallinity is inferred from a single order parameter. Classification thresholds are conservatively defined to ensure that only atoms that meet local configurational entropy, orientational, and symmetry criteria are identified as crystalline.

The evolution of $X_c$ depends strongly on the flow strength [Fig.~\ref{fig:global_FIC}(a)]. At $De=1$, the crystalline fraction remains low and fluctuates in the accessible strain window, without developing the high-crystallinity state observed in the strongest flow. Increasing the flow strength to $De=1.5$ and $De=3$ results in progressively more persistent crystalline growth, reaching approximately $20\%$ and $30\%$, respectively, in the largest strains sampled. A qualitative transition occurs for $De\ge4.5$, where the system exhibits rapid and sustained crystallization, ultimately approaching a high-crystallinity state. The late-strain crystalline fraction increases from approximately $67\%$ at $De=4.5$ to approximately $70$-$75\%$ for higher Deborah numbers. Similarly, the onset of the rapid-growth regime systematically shifts toward a smaller Hencky strain as the flow strength increases. 
Consequently, comparable crystalline fractions were achieved after both fewer accumulated strain and shorter elapsed time. 

The number of connected crystalline domains evolves non-monotonically [Fig.~\ref{fig:global_FIC}(b)]. Here, $N_{\mathrm{clust}}$ counts clusters that contain at least 60 crystalline sites, according to the clustering procedure specified in the Methods section.
For $De\geq4.5$, early crystalline growth is accompanied by an increase in the number of counted domains. The peak domain count increases from approximately 92 in $De=4.5$ to 96, 147, 188, 213, and 259 for $De=6$, 9, 15, 30 and 60, respectively. The strain at this peak decreases from approximately 5.6 at $De=4.5$ to approximately 2.0 at $De=60$. Subsequently, $N_{\mathrm{clust}}$ decreases while $X_c$ continues to increase. The inset shows that most high-$De$ trajectories approach a single or a few connected crystalline domains at late strain. The concurrent increase in $X_c$ and the decrease in domain count indicate that the crystalline material becomes concentrated in fewer connected structures. However, domain counts alone cannot distinguish between domain coalescence and disappearance, both of which may accompany continued crystalline growth. Their relative contributions cannot be determined from the domain-count curves alone.

The crystalline fraction outside the largest connected domain provides a complementary measure of structural reorganization [Fig.~2(c)]. It is defined as $\Delta X_c=X_c-X_{c,\max}=(N_{\mathrm{cryst}}-N_{\max})/N_{\mathrm{tot}}$, where $N_{\mathrm{cryst}}$ and $N_{\max}$ are the total and the largest-domain crystalline-site counts, respectively. Unlike domain count, $\Delta X_c$ measures the amount of crystalline material outside the largest domain, normalized by the total number of sites in the system. For example, at $De=60$ and $\epsilon_H\approx2$, more than 100 crystalline domains containing at least 60 sites coexist [Fig.~2(b)], while approximately 10\% of all system sites (about $10^5$ sites) are crystalline but lie outside the largest domain [Fig.~2(c)]. At higher $De$, $\Delta X_c$ initially increases during the proliferation of the crystalline-domain and subsequently decreases toward zero, while $X_c$ continues to increase, indicating that most of the crystalline sites eventually belong to the largest connected domain. 

The corresponding mechanical response is shown in Figure~\ref{fig:global_stress}. These stress components characterize the anisotropic mechanical conditions that accompany the crystalline development.
The principal planar extensional stress, $N_1 =\sigma_{xx}-\sigma_{yy}$, increases strongly with $De$ [Fig.~\ref{fig:global_stress}(a)].
At larger Deborah numbers, the stress rises rapidly during the first few strain units and subsequently approaches a fluctuating plateau whose magnitude increases systematically with flow strength, reaching nearly $400$ MPa at $De=60$.
Importantly, the accumulation of extensional stress is not itself a consequence of crystallization. Across the flow strengths examined, the stress response develops before appreciable crystalline ordering, as illustrated, for example, by comparing Figs.~\ref{fig:global_FIC}(a) and \ref{fig:global_stress}(a) at $\varepsilon_H\approx2$. This temporal ordering is consistent with the chain stretching, re-coiling, and orientation dynamics previously documented for this polydisperse melt \cite{PDCST}. The subsequent development of crystallinity, therefore, occurs after a substantial flow-induced mechanical response has already been established.

The secondary normal-stress difference, $N_2=\sigma_{yy}-\sigma_{zz}$, measures the difference between stresses in the compression and neutral directions [Fig.~\ref{fig:global_stress}(b)]. Although its magnitude is considerably smaller than that of $\sigma_{xx}-\sigma_{yy}$, it varies systematically with the flow strength. At the highest $De$, a pronounced negative transient is observed during the initial rapid-deformation regime, followed by partial relaxation toward a persistent negative value at higher strain. 
The normal stress in the extension direction, $\sigma_{xx}$, likewise increases with $De$ and approaches an approximately strain-independent response after the startup transient [Fig.~\ref{fig:global_stress}(c)].
The shear stress, $\sigma_{xy}$, fluctuates closely to zero throughout the deformation [Fig.~\ref{fig:global_stress}(d)]. It is consistent with the diagonal velocity gradient tensor imposed and shows that there is no global shear stress accumulated in the system during the extension. 
The global observables in Figs.~\ref{fig:global_FIC} and \ref{fig:global_stress} establish a sequence comprising flow-induced stress buildup, proliferation of crystalline domains, rapid crystalline growth, and a late-stage reduction in domain number. 
The molecular-weight-dependent crystallization and composition of selected early domains are examined in the following sections.

\subsection{Molecular-weight-dependent flow-induced crystallization}
\label{sec:MW_FIC}

To resolve molecular-weight-dependent crystalline participation, the melt is divided into the same five chain-length populations used in our previous study \cite{PDCST}. Here, $C$ denotes the number of united-atom sites in a chain, and bins~1--5 are numbered in descending order of chain length: bin~1, $C\geq3000$; bin~2, $1500\leq C<3000$; bin~3, $750\leq C<1500$; bin~4, $150\leq C<750$; and bin~5, $C<150$. The dimensionless population-resolved fraction $X_{c,b}$ is defined in Eq.~\eqref{eq:Xc_global_bin}; here, it is displayed as a percentage $100X_{c,b}$. The bin normalization separates the crystalline participation of each population from its unequal abundance in the melt.

\begin{figure}[!t]
\centering
\setlength{\tabcolsep}{2pt}
\renewcommand{\arraystretch}{1.0}
\begin{tabular}{cc}
    \includegraphics[width=0.45\textwidth]{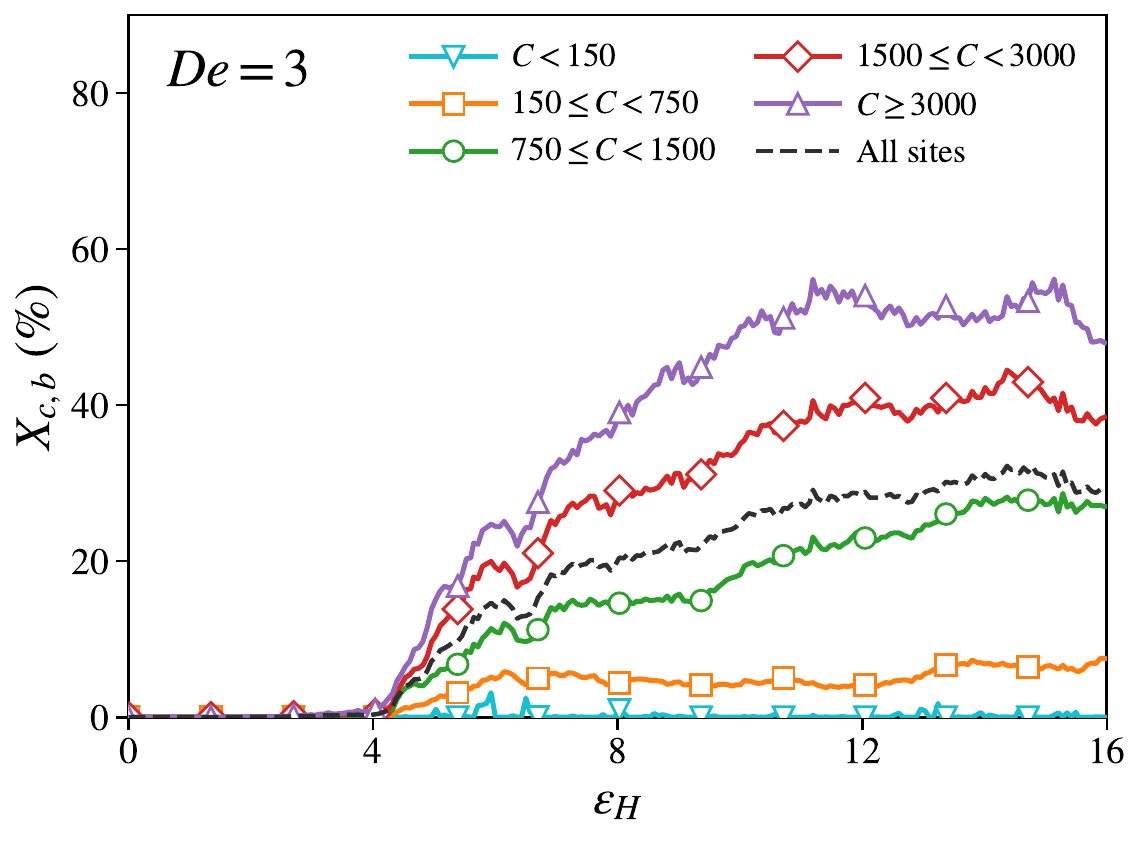}
    &
    \includegraphics[width=0.45\textwidth]{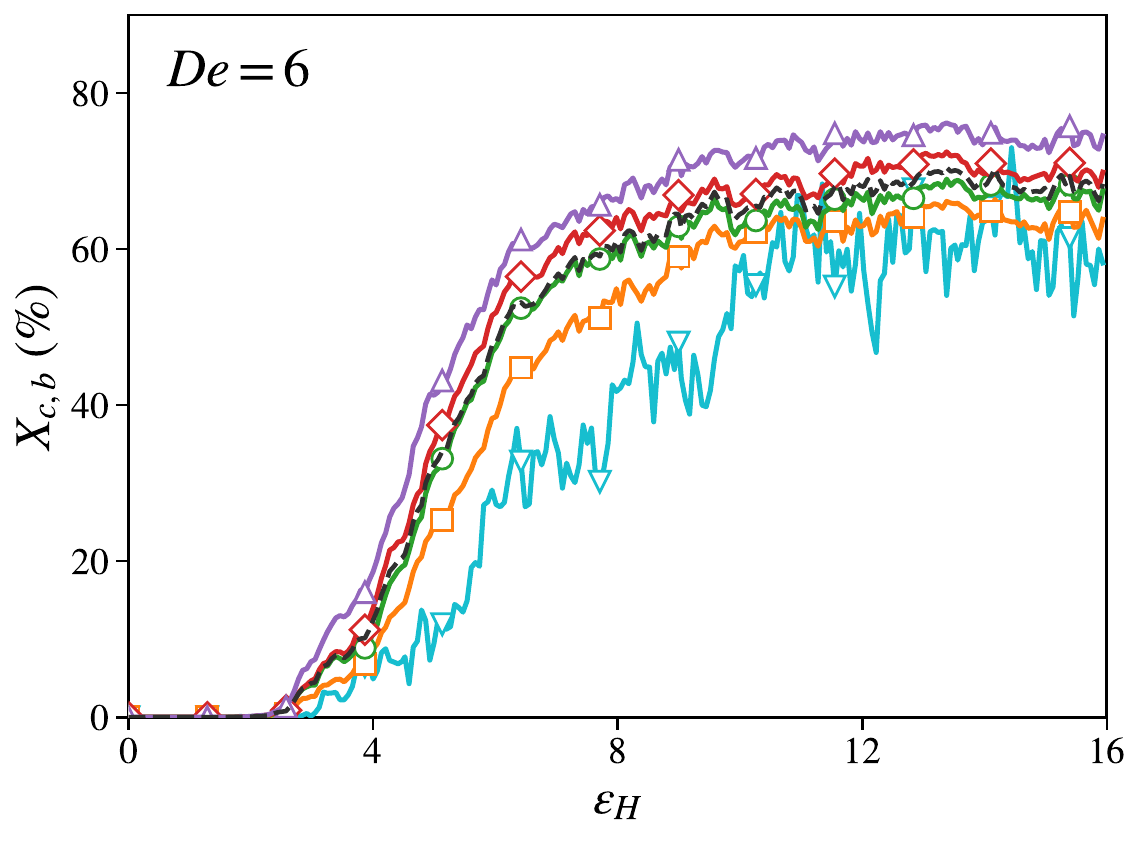}
    \\[-3pt]
    (a)\small & (b)\small
    \\[4pt]

    \includegraphics[width=0.45\textwidth]{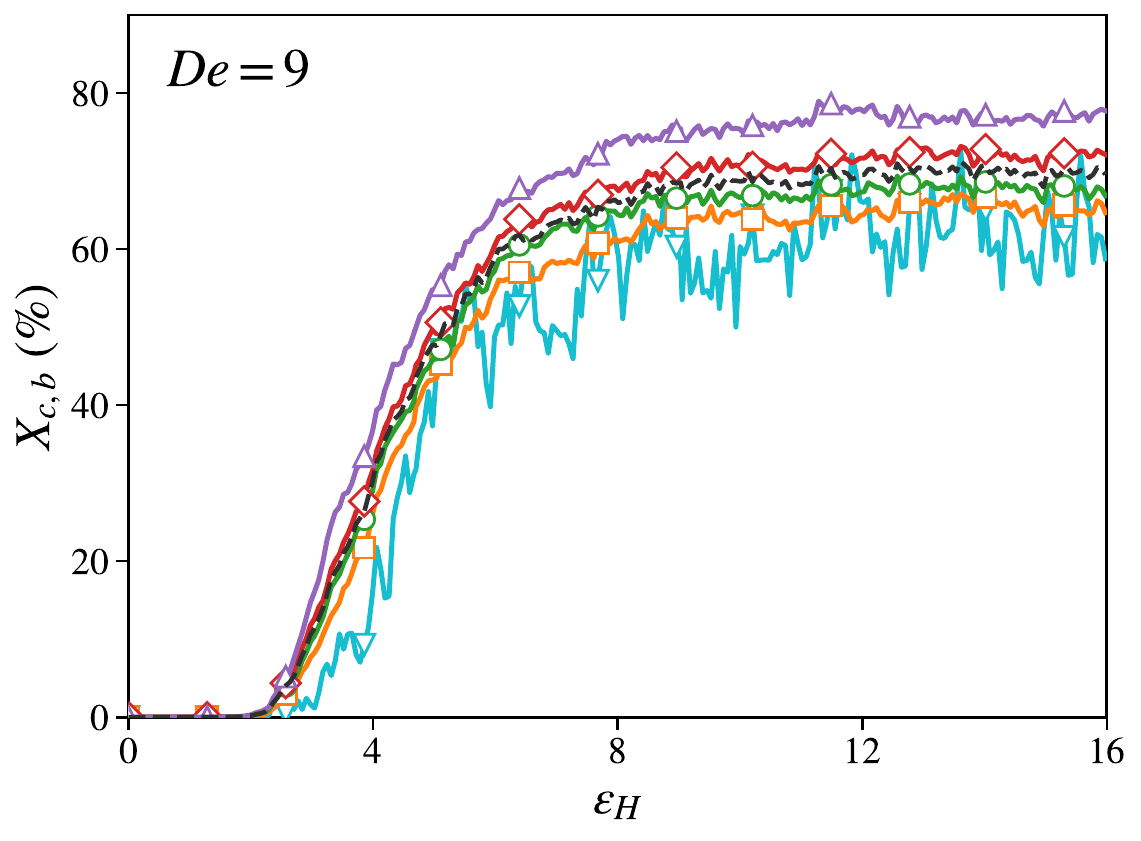}
    &
    \includegraphics[width=0.45\textwidth]{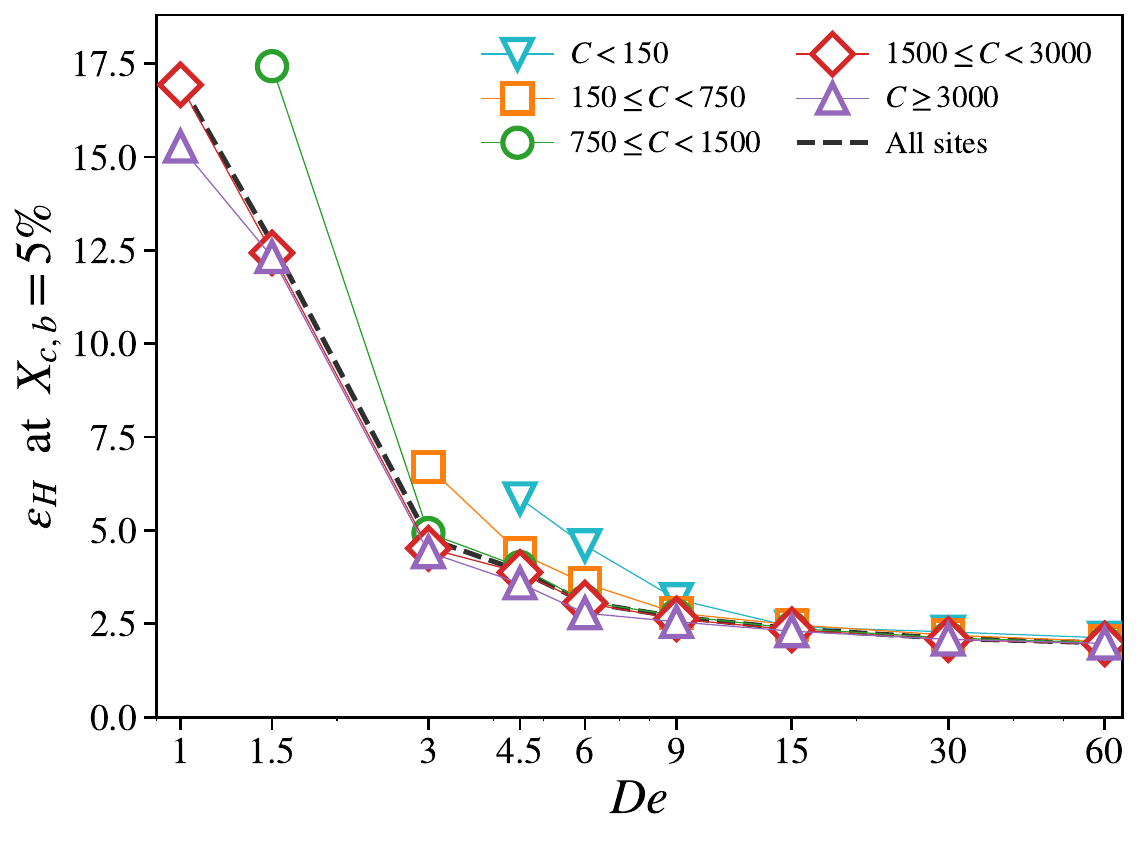}
    \\[-3pt]
    (c)\small & (d)\small
\end{tabular}
\caption{
Molecular-weight-dependent development of flow-induced crystallinity.
Population-resolved crystalline fractions, $X_{c,b}$, are shown as functions
of accumulated Hencky strain for (a) $De=3$, (b) $De=6$, and (c) $De=9$.
The five populations are defined according to chain length $C$, and the
dashed black curve denotes the crystalline fraction calculated over all
sites. (d) Hencky strain at which each population first reaches a sustained
crystalline fraction of $5\%$ as a function of Deborah number. A crossing is
considered sustained when $X_{c,b}\geq5\%$ for at least ten consecutive
saved configurations. Missing points indicate that the corresponding
population does not reach the threshold within the available trajectory.
}
\label{fig:MW_FIC}
\end{figure}

Figure~\ref{fig:MW_FIC}(a)--(c) shows the population-resolved crystalline fractions for $De=3$, 6, and 9; the complete results for all flow strengths are presented in Appendix~\ref{app:MW_crystallization}, Fig.~\ref{fig:app_MW_allDe}. At $De=3$, the $C\geq3000$ population develops the largest crystalline fraction during the growth regime, followed by the $1500\leq C<3000$ and $750\leq C<1500$ populations [Fig.~\ref{fig:MW_FIC}(a)]. A smaller fraction of the $150\leq C<750$ population becomes crystalline over the same strain interval, while the $C<150$ population remains essentially noncrystalline. The response at this flow strength therefore arises from unequal participation of the molecular-weight populations, with crystallization being increasingly dominated by the longer-chain populations.

At $De=6$, all five populations develop substantial crystallinity, with longer-chain populations participating earlier [Fig.~\ref{fig:MW_FIC}(b)]. The $C\geq3000$ population enters the growth regime first, closely followed by the $1500\leq C<3000$ and $750\leq C<1500$ populations. The two shorter-chain populations respond at slightly larger strains. This delay is especially evident for $C<150$, whose crystalline fraction remains below that of larger populations during the early and intermediate stages of growth. At larger strains, population-resolved fractions occupy a narrower range, although their molecular-weight dependence remains evident.

At $De=9$, the same ordering is compressed into an even narrower strain interval [Fig.~\ref{fig:MW_FIC}(c)]. The longer-chain populations continue to develop crystalline order first, but the delay associated with the shorter chains is substantially reduced. All five populations attain appreciable crystallinity within only a few additional strain units, and their subsequent growth occurs over overlapping intervals. Importantly, reduced separation in the timing of crystalline participation does not imply complete loss of molecular-weight dependence: the longest-chain population retains the largest crystalline fraction at late strain, whereas the shortest population remains lower and exhibits substantially larger fluctuations. These fluctuations may be associated with the stretching--refolding dynamics of the shortest chains documented previously for this polydisperse melt \cite{PDCST}.

To compare the strain scales for early crystalline participation, Fig.~\ref{fig:MW_FIC}(d) reports the first confirmed crossing of $X_{c,b}=5\%$ for each population. We denote this strain by $\varepsilon_{H,b}^{(5\%)}$ and identify it with the first saved configuration beginning a series of ten consecutive configurations that satisfy $X_{c,b}\geq5\%$. This persistence condition excludes isolated and short-lived threshold crossings. The threshold provides a measure of early population-level crystalline participation; it is neither the first appearance of an individual crystalline site nor a direct measure of nucleus formation. 

At $De=1$, only bins~1 and 2 satisfy the plotted criterion of $5\%$. At $De=1.5$, bin~3 also reaches it, with greater strain than bins~1 and 2. At $De=3$, bins~1--4 reach the criterion, with bin~4 participating later than the three longer-chain populations; bin~5 does not satisfy the criterion within the available trajectory. All five populations have qualifying crossings at $De\geq4.5$. At intermediate flow strengths, longer-chain populations generally cross the threshold earlier than shorter-chain populations, whereas at $De=15$, 30, and 60 their characteristic crossing strains become closely spaced. This narrowing describes the strain interval over which a small fraction of each population becomes crystalline, not the onset of independent nuclei. The same qualitative dependence on molecular weight and flow strength is observed using sustained crystallinity thresholds of $10\%$, $20\%$, and $40\%$, as shown in Fig.~S2 of the Supporting Information.

The earlier crystalline participation of the longer-chain populations is consistent with the molecular-weight-dependent deformation previously reported for this melt \cite{PDCST}. In that study, the longer-chain populations attained persistent stretched states at lower flow strengths, whereas the shortest chains retained pronounced stretching--refolding dynamics even under strong flow. The present results establish a corresponding hierarchy in crystalline participation: at intermediate $De$, populations that are more strongly and persistently stretched also reach the crystalline state at smaller Hencky strains. However, as the flow strength increases, the differences in the participation strain between molecular-weight populations become progressively smaller. This trend is also consistent with the intermolecular-energy analysis of our previous study, which showed preferential interactions among stretched long-chain populations near $De\approx1$ and increasingly favorable interactions with shorter populations at higher $De$. By $De=4.5$, these energetic changes indicated a substantial reduction in the molecular-weight segregation characteristic of the lower-$De$ regime \cite{PDCST}.

The convergence of $\varepsilon_{H,b}^{(5\%)}$ at high $De$ could indicate a reduced selectivity by molecular weight during nucleation. However, $X_{c,b}$ is a population-averaged measure and cannot establish this directly within each domain. Interestingly, the pronounced dependence on molecular weight at lower $De$ and its progressive reduction at higher $De$ resemble the flow-dependent nucleation selectivity predicted by the polySTRAND model. This correspondence motivates a more direct comparison between MD and polySTRAND. Specifically, we examine the molecular-weight composition of individual nascent crystalline domains and test whether preferential population-level crystallization is reflected in the composition of selected early crystalline domains.

\subsection{Molecular-weight selectivity and comparison with polySTRAND}
\label{sec:polystrand_comparison}

The molecular-weight-resolved crystalline fractions discussed in Sec.~\ref{sec:MW_FIC} describe how ordering develops within each subpopulation during startup. We now consider the composition of the crystalline material itself: which subpopulations are incorporated into early crystalline domains relative to their abundance in the parent melt, and to what extent this selectivity can be described by the melt Kuhn-segment orientation used in polySTRAND \cite{read2020polystrand,anwar2021direct}. Domain selection, composition measures, and conditional model evaluation are defined in Sec.~\ref{sec:methods_polystrand}.

For this comparison, each selected domain contains $60\leq n_d\leq150$ crystalline sites and is drawn from a configuration with $X_c\leq5\%$. Domain compositions are evaluated on a crystalline-site basis, and the selected structures are treated as early crystalline domains rather than independently identified critical nuclei. We evaluated the Kuhn-segment order parameter in the noncrystalline melt and compared the observed site-based domain enrichment with GO-polySTRAND predictions using Eqs.~\eqref{eq:kuhn_P2_methods}--\eqref{eq:composition_distance_methods}.

\begin{figure*}[t]
\centering
\setlength{\tabcolsep}{2pt}
\renewcommand{\arraystretch}{1.0}
\begin{tabular}{ccc}
\includegraphics[width=0.33\textwidth]{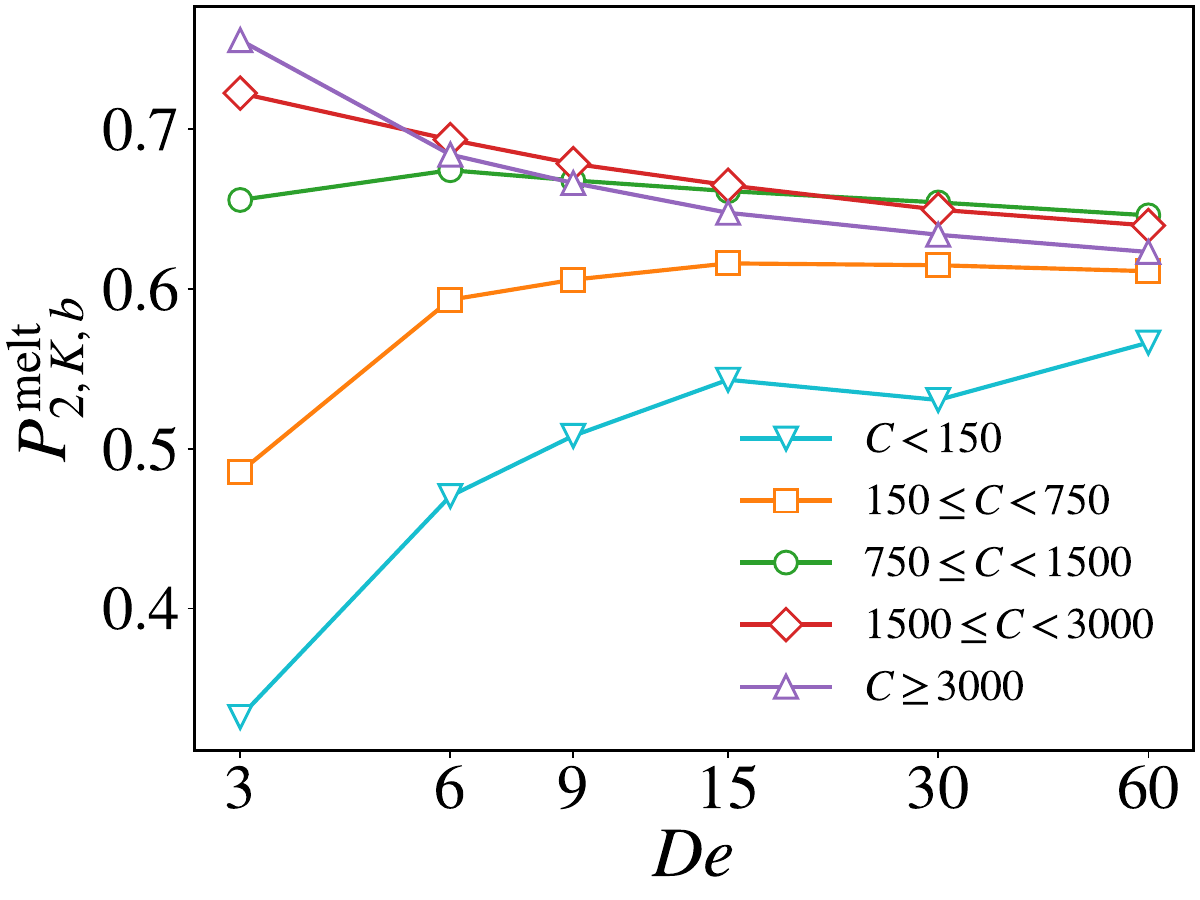} &
\includegraphics[width=0.33\textwidth]{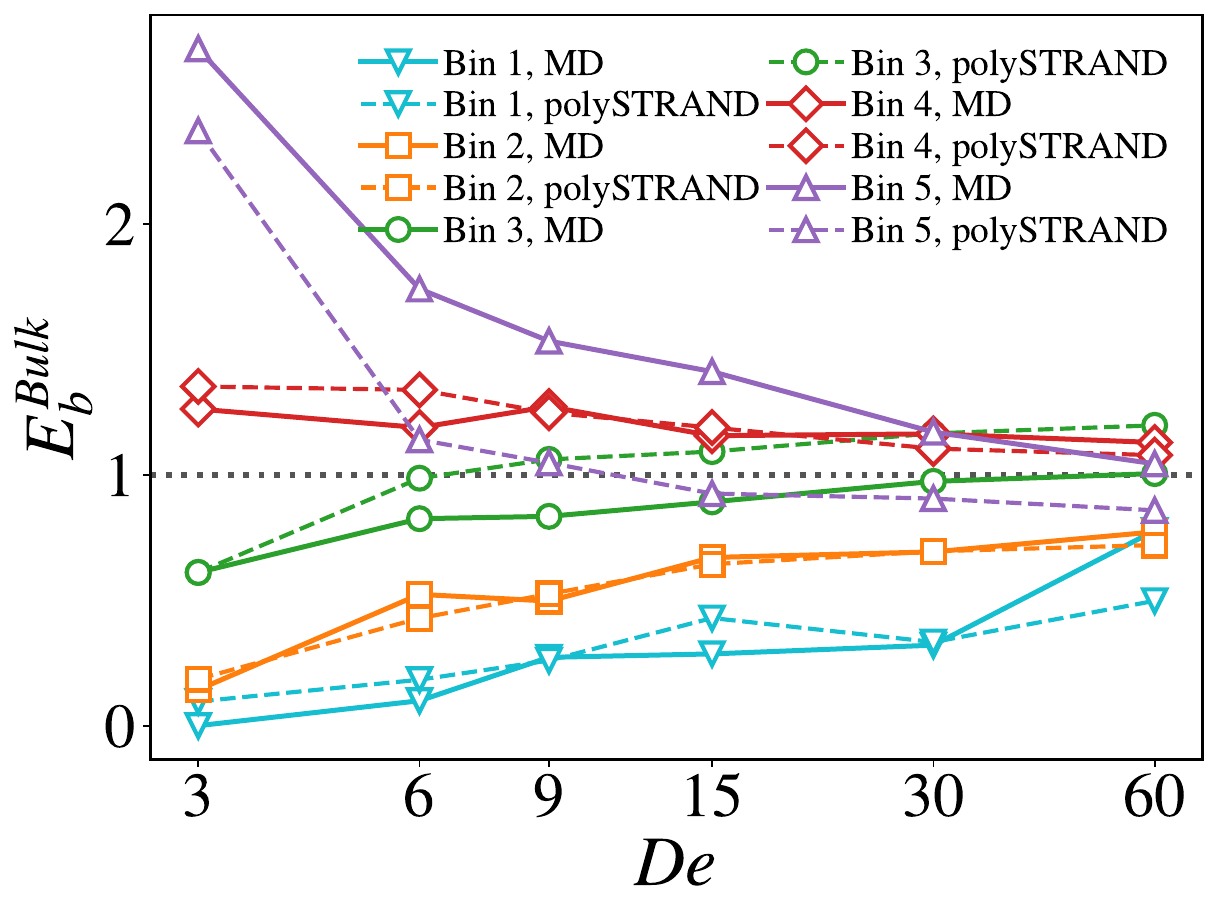} &
\includegraphics[width=0.33\textwidth]{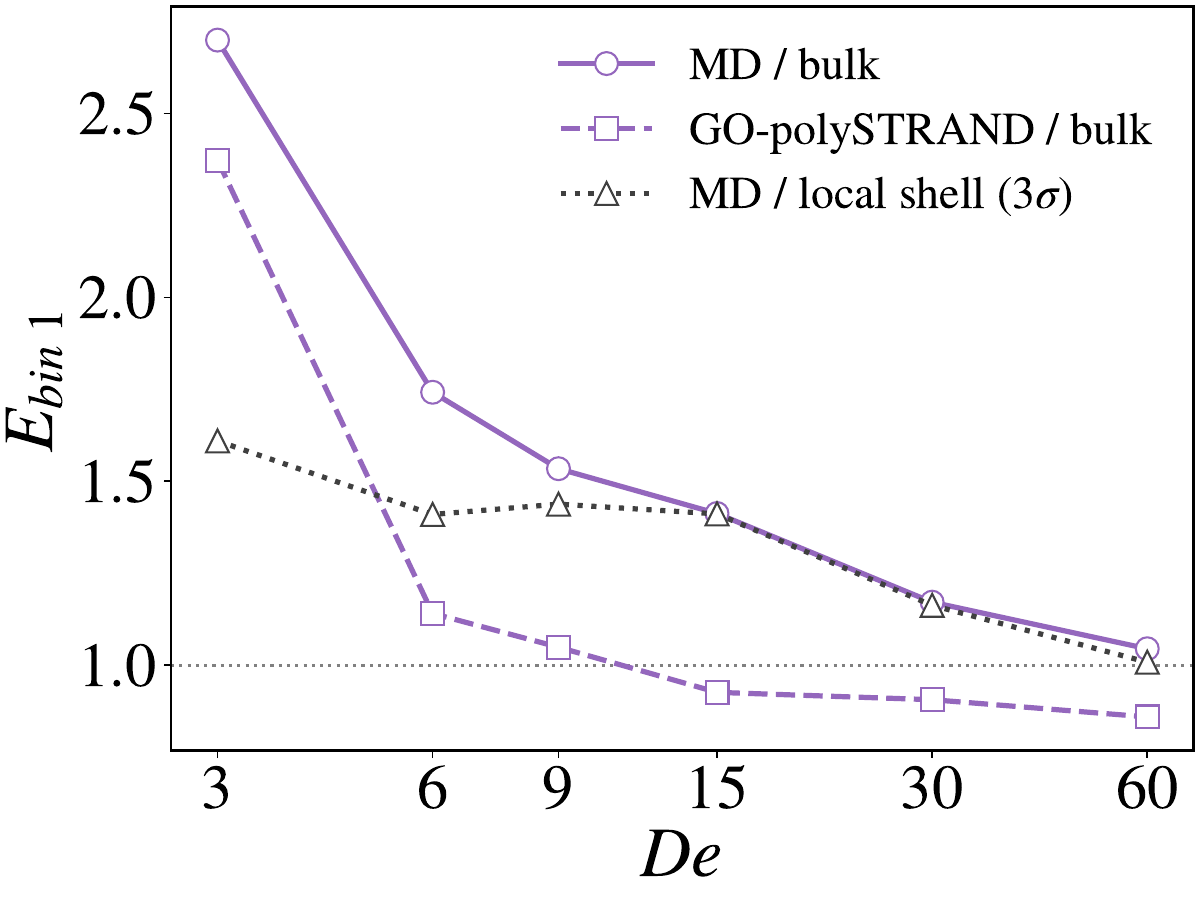}\\
(a) & (b) & (c)\\[2pt]
\end{tabular}
\caption{Molecular-weight selectivity of early crystalline domains and comparison with GO-polySTRAND for $60\leq n_d\leq150$ and $X_c\leq5\%$. Molecular-weight bins are numbered from the longest (bin 1) to the shortest (bin 5). (a) Kuhn-segment nematic order parameter, $P_{2,K,b}^{\mathrm{melt}}$, calculated from noncrystalline Kuhn segments and weighted by the crystalline-site counts of the selected domain observations.  (b) Domain enrichment relative to the parent melt, $E_b^{\mathrm{bulk}}=f_b^{\mathrm{dom}}/f_b^{\mathrm{bulk}}$, from MD (solid lines) and the original GO-polySTRAND model (dashed lines) with a common coupling parameter, $\Gamma=1.7190$. (c) Enrichment of the longest population, $E_{bin~1}$ where $bin~1$ corresponds to $C\geq3000$, relative to the bulk melt and to the noncrystalline material within a $3\sigma_{i}$ shell surrounding the selected domains (dotted line). The dashed line is the original GO-polySTRAND prediction relative to the bulk melt. 
The horizontal dotted line at unity denotes enrichment equal to one relative to the corresponding reference population. 
}
\label{fig:polystrand}
\end{figure*}

Figure~\ref{fig:polystrand}(a) shows that the relative Kuhn-scale orientation of different molecular-weight subpopulations changes with flow strength. At $De=3$, the longest chains ($C\geq3000$) have the largest weighted mean orientation, $\overline{P}_{2,K,1}^{\mathrm{melt}}\simeq0.762$, followed by the $1500\leq C<3000$ population ($\overline{P}_{2,K,2}^{\mathrm{melt}}\simeq0.729$). From $De=6$ onward, the second-longest population becomes slightly more strongly oriented than the longest chains. At $De=30$--60, the largest mean orientation instead occurs in the $750\leq C<1500$ population. The time-resolved melt orientation data in Fig.~S3 provide the corresponding evolution over the early-domain sampling interval for different flow strengths.

The MD compositions reveal a molecular-weight selectivity that is related to, but not determined solely by, the ordering of $P_{2,K,b}^{\mathrm{melt}}$. As shown by the solid lines in Fig.~\ref{fig:polystrand}(b), the longest chain subpopulation remains strongly enriched over $De=3$--15, with bulk-reference enrichment factors of approximately $2.70$, $1.74$, $1.53$, and $1.41$, respectively. The enrichment decreases to $1.17$ at $De=30$ and $1.05$ at $De=60$, approaching the parent-melt representation under stronger flow. The second-longest population is more modestly enriched, whereas shorter populations are generally depleted at lower $De$ and approach their bulk abundances as $De$ increases. This weakening of molecular-weight selectivity is also consistent with the convergence of crystallization-onset strains between the different populations at higher $De$ (Sec.~\ref{sec:MW_FIC}).

The original GO-polySTRAND model employs one coupling parameter, $\Gamma=1.7190$, for all molecular-weight populations and flow strengths. It captures the broad reduction in molecular-weight selectivity as $De$ increases, but it does not reproduce the detailed domain compositions [Fig.~\ref{fig:polystrand}(b)]. The discrepancy is especially pronounced at $De=6$--15: in the melt, the longest chains have slightly lower Kuhn-scale orientation than the second-longest population, and the common model $\Gamma$ predicts that they are less enriched. However, in NEMD domain compositions, the longest chains remain in the more enriched population. The model predicts long-chain enrichment factors of approximately $1.14$, $1.05$, and $0.93$ at $De=6$, 9 and 15, compared to $1.74$, $1.53$, and $1.41$ in NEMD. Discrepancies in the intermediate populations further show that the limitation is not restricted to a single molecular-weight bin.

To distinguish domain selectivity from local molecular-weight segregation, we also compare each crystalline-domain composition with the noncrystalline melt in a surrounding $3\sigma_{ij}$ shell, using the local enrichment defined in Sec.~\ref{sec:methods_polystrand}. The bulk and local-reference enrichment values are compared in Fig.~\ref{fig:polystrand}(c). At $De=3$, this local environment itself is long-chain rich, but the crystalline domains are further enriched relative to it, with $E_{1}^{\mathrm{local,MD}}\simeq1.61$. At $De=6$, 9, and 15, the surrounding shell is approximately bulk-like, while the domains retain local enrichment factors of about $1.4$. The excess of very long chains at these flow strengths therefore cannot be attributed solely to an elevated concentration of long chains in the immediate domain neighborhood. The local enrichment decreases to approximately $1.16$ at $De=30$ and $1.01$ at $De=60$. 

We therefore examined whether the assumption of a population-independent coupling between melt orientation and crystallization preference contributes to the mismatch. In a molecular-weight-dependent extension of GO-polySTRAND, the orientation term is written as
\begin{equation}
\Delta f_{b,d}=\Gamma_b P_{2,K,b}^{\mathrm{melt}}~,
\label{eq:polystrand_bin_gamma}
\end{equation}
where $P_{2,K,b}^{\mathrm{melt}}$ refers to the noncrystalline melt in the configuration containing domain $d$. The bulk molecular-weight fractions, the observed domain stem-to-site ratios, and the conditional model normalization are unchanged. A set of coupling coefficients is fitted jointly across the six flow conditions by minimizing the equal-$De$ mean of the composition distance of the five boxes with a quadratic regularization penalty ($\lambda=0.01$). The fitting objective and the cross-validation protocol are given in Eq.~\eqref{eq:polystrand_M5_objective} and Appendix \ref{app:polystrand_M5}, Tables~\ref{tab:sm_M5_coefficients} and \ref{tab:sm_M5_transfer}. The four more-populated bins have adjustable coefficients, while the coupling of the shortest-chain bin is constrained to equal that of the adjacent bin because its parent-melt site fraction is only $\simeq0.0025$; all five bins remain in the composition calculation.

The resulting coupling coefficients, ordered from the longest population to the shortest population, are $\boldsymbol{\Gamma}=(1.5457,1.5097,1.4727,1.5002,1.5002)$. They do not exhibit a monotonic dependence on molecular weight: the smallest fitted coefficient belongs to the intermediate population $750\leq C<1500$. The common-$\Gamma$ result is not a weighted average of these independently optimized coefficients. The coefficients should thus be understood as effective parameters within the conditional composition model, rather than separately measured microscopic free-energy coefficients or evidence for a unique molecular-weight dependence. In particular, different combinations of parameters can produce similar compositions when the melt orientations of the species are close; fitting and parameter-conditioning results are provided in Appendix~\ref{app:polystrand_M5}, Table~\ref{tab:sm_M5_coefficients}.

\begin{figure*}
\centering
\setlength{\tabcolsep}{2pt}
\renewcommand{\arraystretch}{1.0}
\begin{tabular}{cc}
\includegraphics[width=0.46\textwidth]{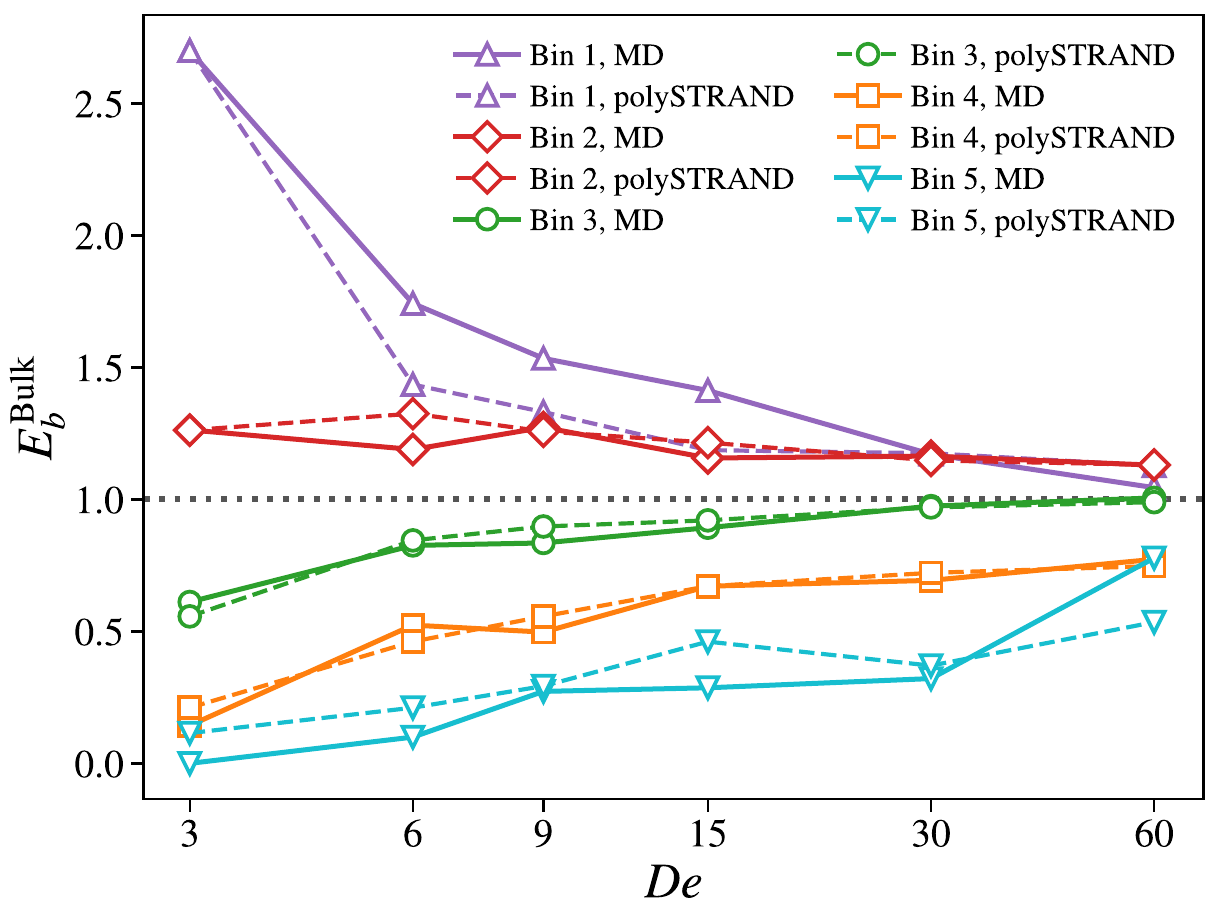} &
\includegraphics[width=0.485\textwidth]{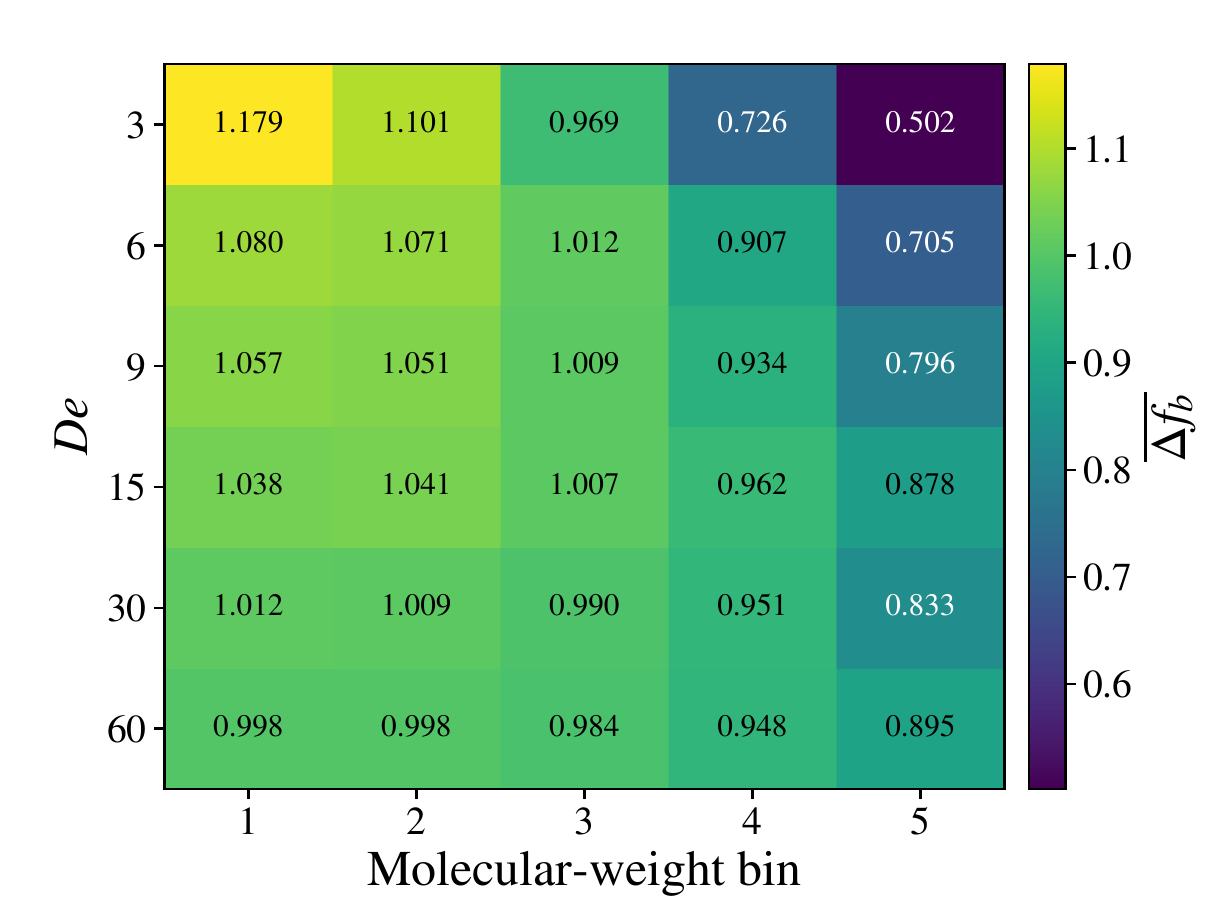} \\
(a) & (b)
\end{tabular}
\caption{Molecular-weight-dependent GO-polySTRAND extension for
early crystalline domains ($60\leq n_d\leq150$, $X_c\leq5\%$). (a) Comparison of MD enrichment with GO-polySTRAND predictions using bin-dependent coupling coefficients, $\boldsymbol{\Gamma}=(1.5457,1.5097,1.4727,1.5002,1.5002)$, with $\Gamma_5=\Gamma_4$; the fitted parameters are shared across all $De$. (b) Mean dimensionless orientation contribution, $\overline{\Delta f_b}=\Gamma_b\overline{P}_{2,K,b}^{\mathrm{melt}}$, evaluated with the coupling parameters used in panel (a). This model contribution is not an independently measured crystallization free-energy barrier.}
\label{fig:polystrand_gamma_bin}
\end{figure*}

Figure~\ref{fig:polystrand_gamma_bin}(a) compares the modified predictions with the same NEMD data used in Fig.~\ref{fig:polystrand}(b). The mean composition distance, evaluated with equal weight for each $De$, decreases from $\overline{D}_{\mathrm{comp}}=0.06502$ for the common-$\Gamma$ model to $0.02477$ for the molecular-weight-dependent extension, corresponding to a $61.9\%$ reduction. The composition discrepancy decreases at each of the six flow strengths. For the longest population, the modified model gives enrichment factors of approximately $2.70$, $1.43$, $1.33$, $1.19$, $1.18$, and $1.13$ at $De=3$, 6, 9, 15, 30 and 60. Thus, the agreement is substantially improved, particularly at low $De$, but the model continues to underpredict the enrichment of the longest-chain population (bin~1) at $De=6$ --15 and slightly overpredict it at $De=60$. At $De=15$, it also predicts $E_1/E_2\simeq0.98$, compared to $1.22$ in MD. Therefore, a reduced overall composition error does not imply a full recovery of the observed enrichment ordering.

To examine what changes within the orientation-based description, Fig.~\ref{fig:polystrand_gamma_bin}(b) shows $\overline{\Delta f_b}(De)=\Gamma_b\overline{P}_{2,K,b}^{\mathrm{melt}}(De)$. Here, the fitted $\Gamma_b$ are fixed across $De$; the variations with flow strength arise from the NEMD melt orientations. At $De=3$, the longest chains have the largest effective orientation contribution. As $De$ increases, the contributions of the high-molecular-weight populations become closer, and the differences between the two longest populations are small by $De=6$--15. The heatmap thus shows how the fitted molecular-weight couplings act together with the measured orientations, without implying that $\Gamma_b$ itself changes with $De$ or that $\Delta f_b$ represents the full nucleation barrier.

We further tested whether the original discrepancy depends on the precise division between the two highest molecular-weight populations. Repartition of the longest chains as $C\geq2500$ and the adjacent population as $1500\leq C<2500$ increases the longest chain population from 34 to 64 chains without changing the selected domains. The same qualitative disagreement between MD enrichment and the original orientation-based model persists over $De=6$--15 (Fig.~S8). Leave-one-chain-out tests further indicate that the behavior is not controlled by an individual very-long chain. These tests support the robustness of the observed discrepancy; they are not independent tests of the fitted $\Gamma_b$ values according to the alternative bin definitions.

The reduction in molecular-weight selectivity under stronger flow is qualitatively consistent with the results of the shear simulations of Anwar and Graham \cite{anwar2021direct}, which showed a weaker dependence of induction time on the composition of the mixture at the highest shear rate considered. The flow kinematics, molecular-weight distributions, and other simulation conditions differ, so the comparison is limited to this broad trend. Finally, the present results are drawn from one startup realization per $De$, and repeated domain observations are temporally correlated. The analysis therefore does not provide trajectory-to-trajectory uncertainty. Together, the NEMD comparison and model extension show that a population-independent coupling based solely on second-order Kuhn-segment orientation does not fully account for early-domain molecular-weight selectivity. Allowing an effective molecular-weight dependence substantially improves the conditional compositions, but fitted couplings do not establish the microscopic origin of this selectivity. Moreover, the bin-dependent extension requires four fitted coefficients, which must be calibrated using molecular-weight-resolved crystalline-domain compositions. This dependence on population-specific data limits its applicability when such measurements are unavailable. These considerations motivate us to examine higher-order Kuhn-segment orientational moments as one-parameter alternatives in the following subsection.

\subsection{Higher-order Kuhn-segment orientation and molecular-weight selectivity}
\label{sec:fic_higher_orientation}

The discrepancies between the observed early-domain compositions and the original GO-polySTRAND predictions raise the question of whether second-order Kuhn-segment orientation sufficiently characterizes the orientational state relevant to molecular-weight selection. The inability of a single second-order moment to specify uniquely an orientational distribution has long been recognized in orientation theory, and combining $P_2$ and $P_4$ has been shown to improve the reconstruction and classification of orientational distributions compared to $P_2$ alone \cite{Andersson1980,Labarthet2000}. Higher-order moments, including $P_4$ and $P_6$, characterize additional features of the angular distribution that are not determined by $P_2$ alone.

\begin{figure*}[!t]
\centering
\setlength{\tabcolsep}{2pt}
\renewcommand{\arraystretch}{1.0}
\begin{tabular}{ccc}
\includegraphics[width=0.33\textwidth]{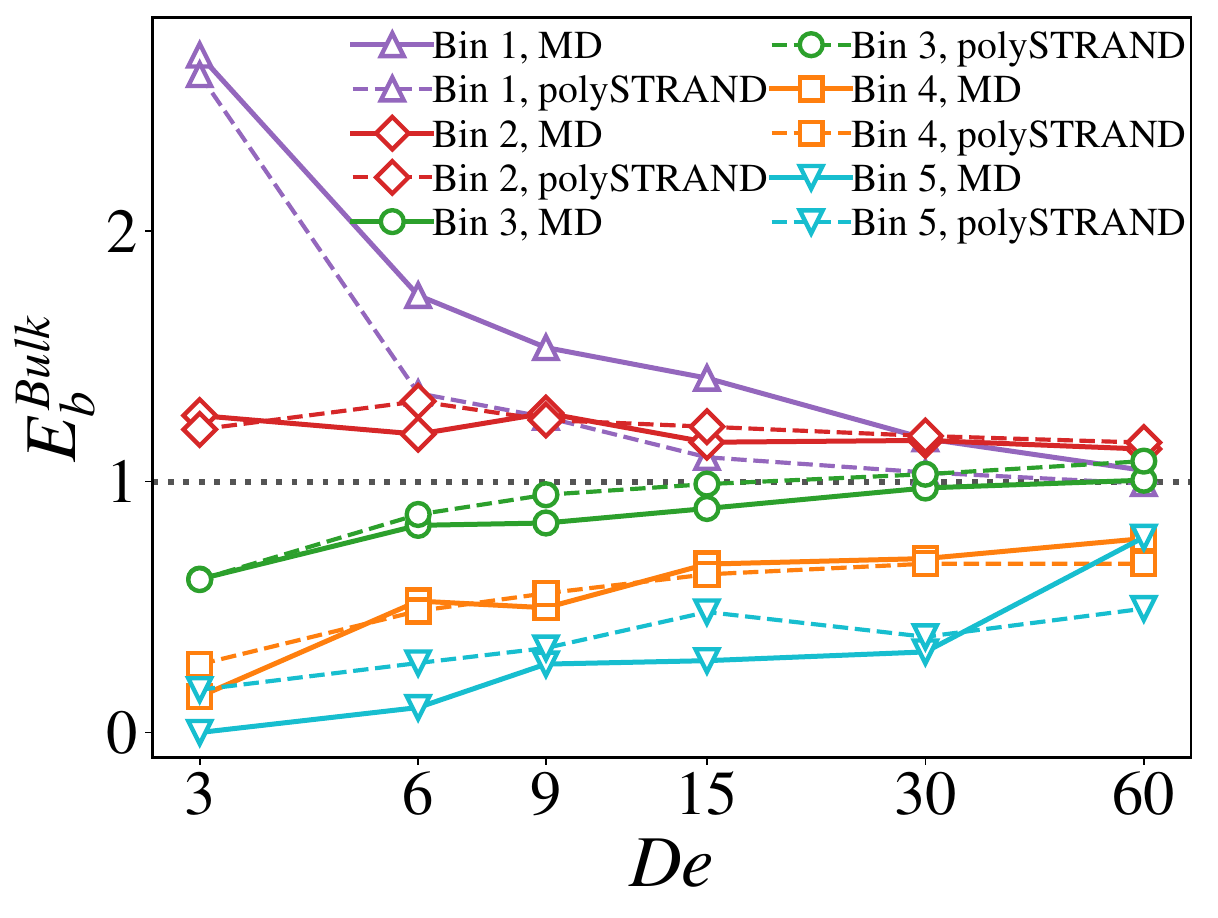} &
\includegraphics[width=0.33\textwidth]{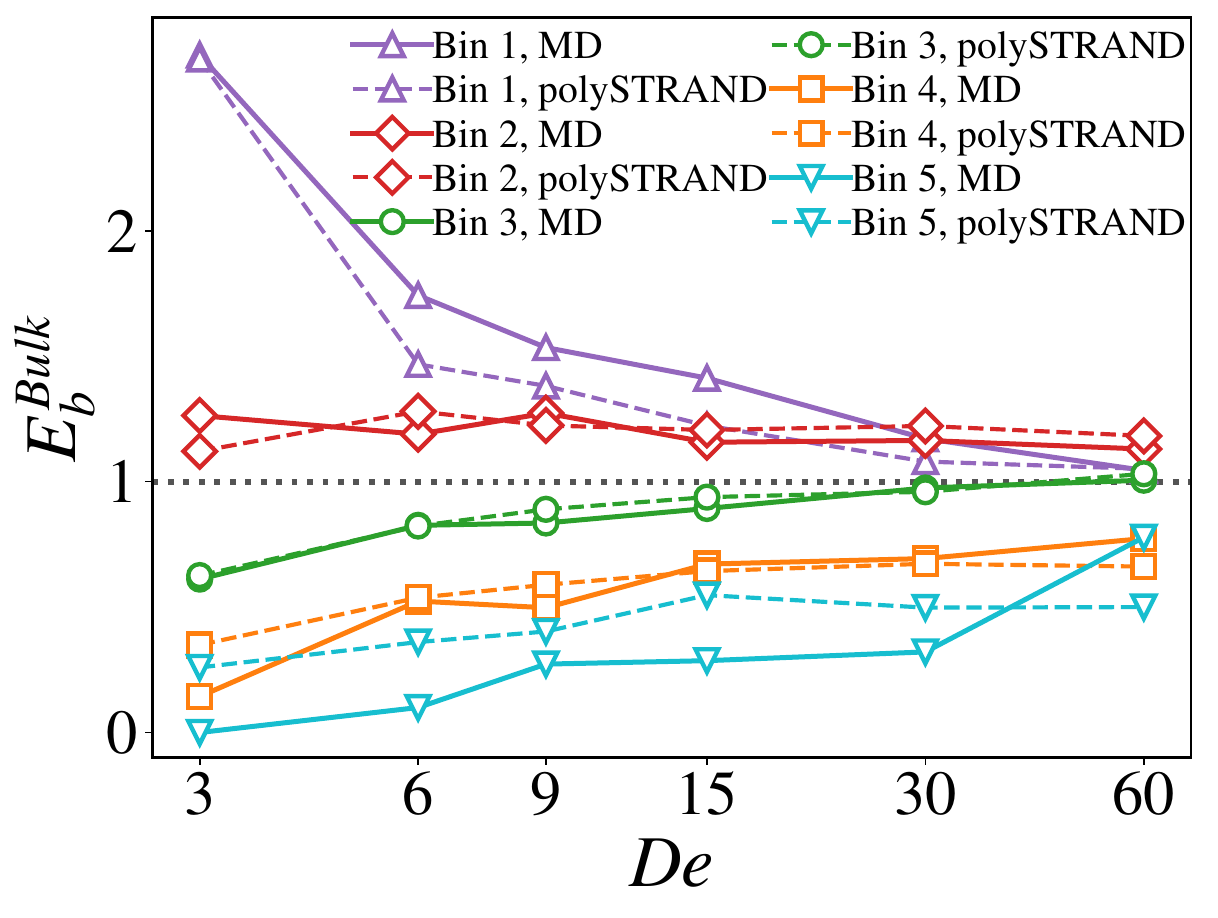} &
\includegraphics[width=0.33\textwidth]{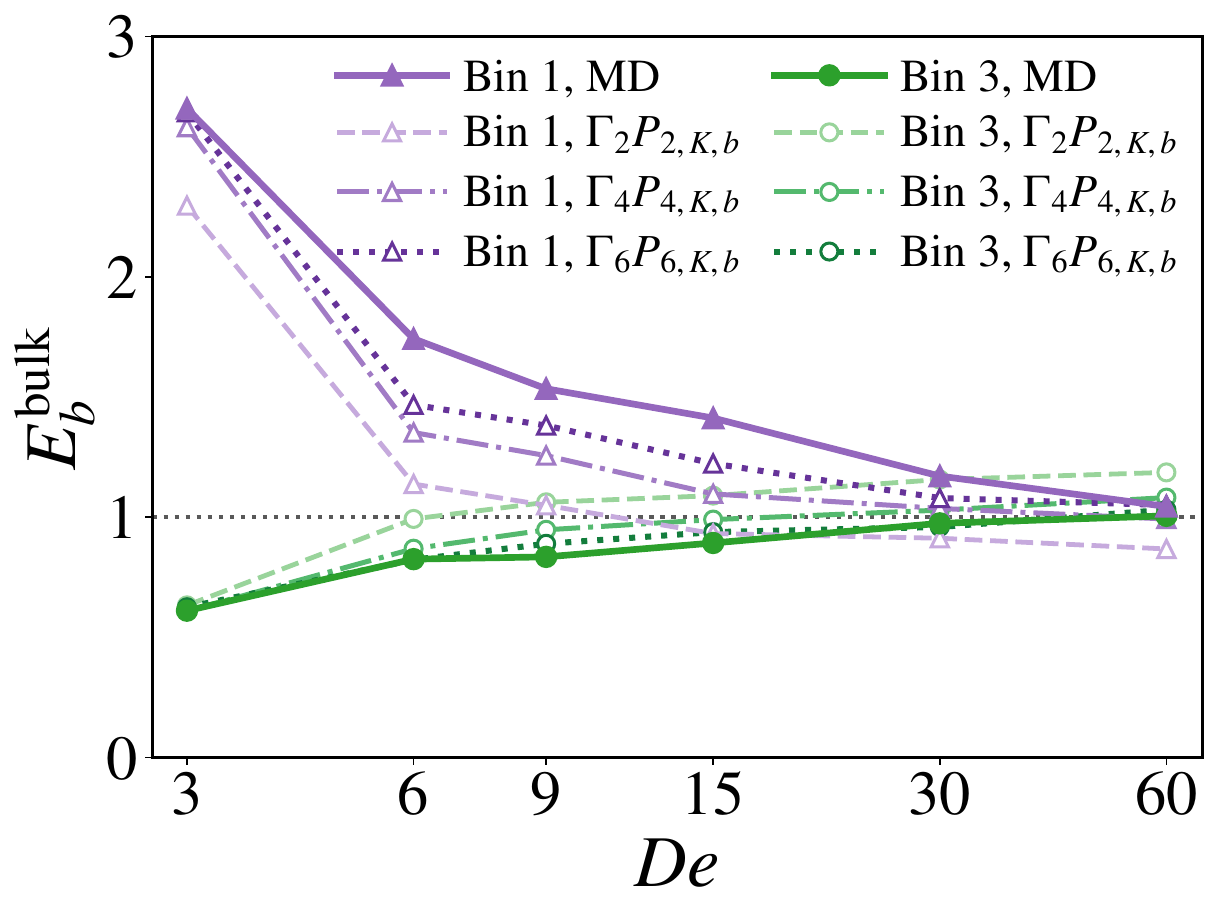} \\
(a) & (b) & (c) 
\end{tabular}
\caption{GO-polySTRAND predictions for early-domain molecular-weight composition obtained using higher-order Kuhn-segment orientational moments in the flow-dependent contribution $\Delta f_b$: (a) $P_{4,K,b}^{\mathrm{melt}}$ and (b) $P_{6,K,b}^{\mathrm{melt}}$. (c) Comparison of MD enrichment with the common-coupling GO-polySTRAND predictions based on $P_2$, $P_4$, and $P_6$ for the longest (bin 1) and intermediate (bin 3) molecular-weight populations.}
\label{fig:polystrand_P4_P6}
\end{figure*}

We examine whether the higher-order moments defined in Eqs.~\eqref{eq:fic_higher_moments} and \eqref{eq:fic_legendre_polynomials} improve the GO-polySTRAND predictions. Specifically, we replace $P_{2,K,b}^{\mathrm{melt}}$ in the orientation contribution with $P_{4,K,b}^{\mathrm{melt}}$ or $P_{6,K,b}^{\mathrm{melt}}$. All three moments were evaluated from the same noncrystalline and nonoverlapping 11-bond Kuhn segments. For a direct comparison, the coupling coefficients for $P_2$, $P_4$, and $P_6$ were fitted independently to the same selected observations in the early-domain ($60\leq n_d\leq150$, $X_c\leq0.05$), minimizing the mean distance of total-variation composition with equal weight assigned to each $De$. The resulting coefficients are $\Gamma_2=1.7190$, $\Gamma_4=1.2494$, and $\Gamma_6=1.4054$. The corresponding GO-polySTRAND predictions are compared with NEMD in Fig.~\ref{fig:polystrand_P4_P6}.

The mean composition distance decreases from $\overline{D}_{\mathrm{comp}}=0.06502$ for the $P_2$ model to $0.03953$ and $0.03378$ for the $P_4$ and $P_6$ models, respectively. The $P_6$ formulation provides the lowest mean discrepancy, although $P_4$ performs better at $De=3$. Thus, incorporating higher-order orientational moments improves the prediction of conditional crystalline-domain composition while retaining a single fit coefficient. The improvements are particularly evident for the populations of the longest and intermediate molecular-weight chains [Fig.~\ref{fig:polystrand_P4_P6}(c)]. Nevertheless, higher-order formulations continue to underpredict the enrichment of the longest-chain population at intermediate $De$. The statistical significance of these remaining discrepancies cannot be established from the present simulations, which comprise only one independent trajectory per $De$.

Although the four-parameter molecular-weight-dependent $P_2$ model achieves a lower full-data composition distance ($0.02477$), the single-parameter $P_6$ model achieves comparable performance in leave-one-$De$-out tests, with mean hold-out distances of $0.03673$ and $0.03744$, respectively (Appendix~\ref{app:polystrand_M5}). These results demonstrate that higher-order orientational information improves the description of early-domain molecular-weight selectivity without requiring population-specific coupling coefficients. However, the remaining discrepancies and the absence of independent simulation replicas prevent a definitive assessment of whether additional orientational descriptors or coupling terms are warranted. The GO-polySTRAND predictions remain conditioned on the observed early-domain properties rather than providing independent predictions of nucleation rates or barriers.

\section{Conclusions}
\label{sec:conclusions}
Using nonequilibrium molecular dynamics simulations, we investigated flow-induced crystallization in an entangled polydisperse polyethylene melt subjected to isothermal planar elongational flow. Increasing flow strength accelerated crystallization and reduced the molecular-weight dependence of crystallization onset, leading to progressively weaker molecular-weight selectivity within the earliest crystalline domains. The longest-chain population was strongly enriched in the crystalline domains at low and intermediate Deborah numbers, but this enrichment decreased systematically with increasing flow strength and approached the bulk melt composition at the highest Deborah numbers examined. These results establish that molecular-weight fractionation is a quantitative and flow-dependent characteristic of flow-induced crystallization. 

Comparison with GO-polySTRAND predictions provided a direct assessment of the molecular descriptors governing crystalline-domain selection. Although the original model reproduced the overall reduction in molecular weight selectivity with increasing flow strength, it systematically underpredicted incorporation of the longest chains and overpredicted that of intermediate-molecular weight populations. Allowing the coupling between orientation and crystallization propensity to vary with molecular weight improved the fitted domain compositions but did not eliminate systematic deviations. Separately, incorporation of the orientation moments of the fourth- and sixth-order Kuhn-segments yielded further improvement while retaining a single coupling coefficient across all molecular-weight populations and flow conditions, with the \(P_{6,K}\)-based model providing near-quantitative agreement with the NEMD results. 

Together, these results demonstrate that molecular selection during flow-induced crystallization is governed by orientational information beyond that contained in the conventional second-order nematic order parameter. The improved performance obtained from the fourth- and sixth-order Kuhn-segment orientational moments indicates that features of the orientational distribution beyond its second moment contribute to the composition of the early crystalline domain. Although higher-order orientation significantly improves prediction of molecular-weight fractionation, the remaining discrepancies indicate that the relationship between melt orientation and crystalline-domain composition is not yet fully resolved. More broadly, these findings establish the molecular-weight-resolved crystalline-domain composition as a sensitive benchmark for testing and refining molecular theories of flow-induced crystallization.


\section*{Supplementary Material}
The Supporting Information provides additional analyses of crystalline-domain populations, molecular-weight-resolved crystallization thresholds, strain-dependent Kuhn-segment orientation, domain-composition averaging, early-domain selection criteria, fitted coupling sensitivity, and alternative molecular-weight bin boundaries.

\section*{Acknowledgments}
The authors acknowledge the Texas Advanced Computing Center (TACC) at the University of Texas at Austin for providing high-performance computing resources used in the large-scale molecular dynamics simulations. Post-processing and data analysis were performed using the computational infrastructure provided by ISAAC at the University of Tennessee, Knoxville. Financial support was provided by the Materials Research and Innovation Laboratory (MRAIL) at the University of Tennessee, Knoxville.

\section*{Author Declarations}
\subsection*{Conflict of Interest}
The authors have no conflict of interest to disclose.

\subsection*{Author Contributions}
Elyar Tourani: Conceptualization (equal); Methodology (equal); Investigation (equal); Data curation (equal); Writing – original draft (equal); Writing – review \& editing (equal).\\
M. Hadi Nafar Sefiddashti: Conceptualization (equal); Methodology (equal); Investigation (equal); Data curation (equal); Writing – original draft (equal); Writing – review \& editing (equal).\\
Brian J. Edwards: Conceptualization (equal); Methodology (equal); Formal analysis (equal); Supervision (equal); Writing – review \& editing (equal).\\
Bamin Khomami: Conceptualization (equal); Methodology (equal); Formal analysis (equal); Supervision (equal); Acquisition of funding (lead); Writing – review \& editing (equal).

\clearpage
\section*{Appendix}
\appendix

\section{Molecular-weight-resolved crystalline development}
\label{app:MW_crystallization}

\begin{figure}[!t]
\centering
\includegraphics[width=\textwidth,height=0.58\textheight,keepaspectratio]{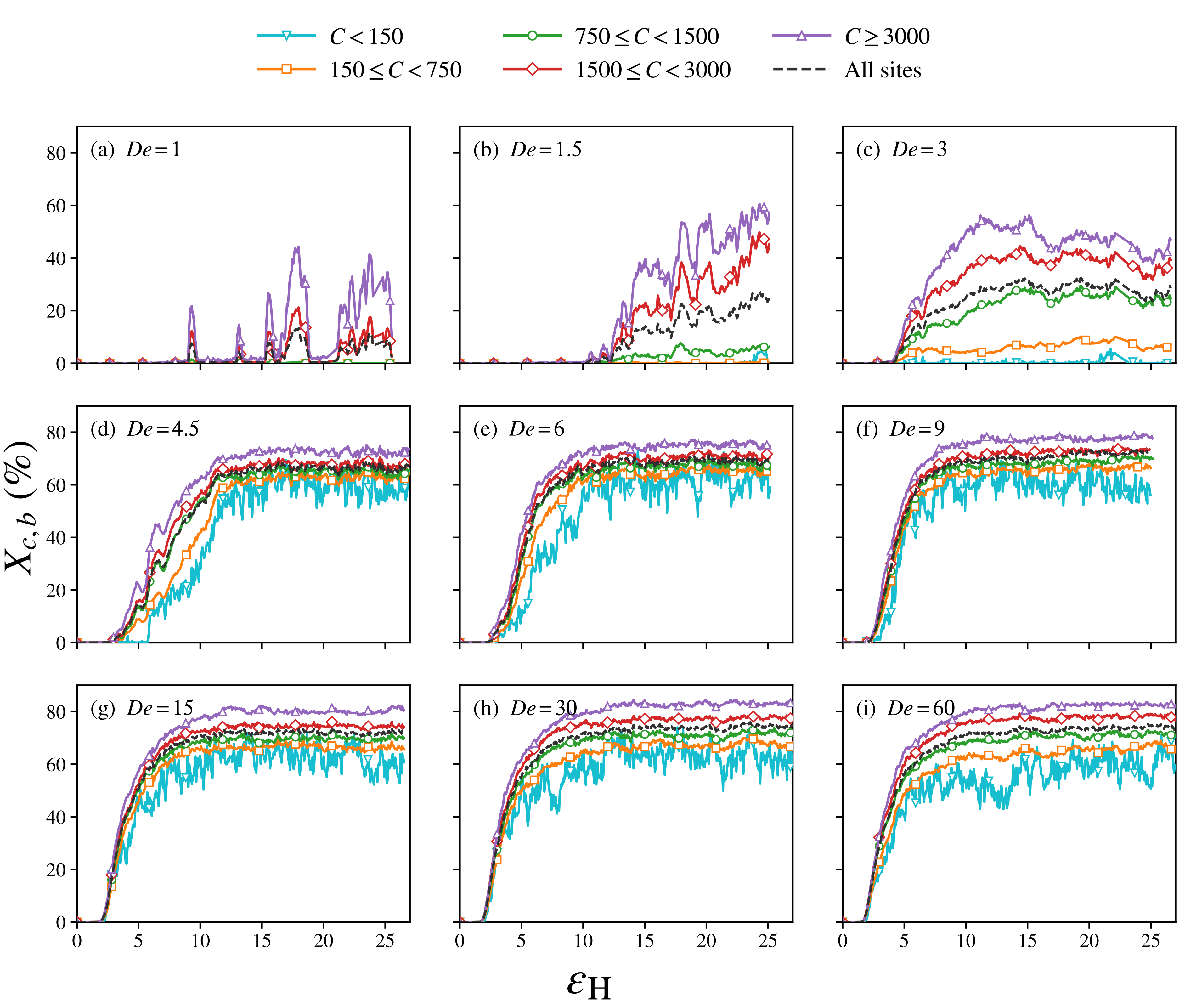}
\caption{Molecular-weight-resolved crystalline development across all nine Deborah numbers. The crystalline fraction within each molecular-weight population, $X_{c,b}$, is shown as a function of accumulated Hencky strain, $\epsilon_H$, for (a) $De=1$, (b) 1.5, (c) 3, (d) 4.5, (e) 6, (f) 9, (g) 15, (h) 30, and (i) 60. The five populations are defined according to chain length $C$, and the dashed black curve denotes the crystalline fraction calculated over all sites, $X_c$.}
\label{fig:app_MW_allDe}
\end{figure}

The complete molecular-weight-resolved crystallinity trajectories are presented in Fig.~\ref{fig:app_MW_allDe} for all nine Deborah numbers investigated. These results complement the representative cases shown in the main text and illustrate how the differences in crystalline development among molecular-weight populations evolve with increasing flow strength.

\section{Orientational couplings in GO-polySTRAND}
\label{app:polystrand_gamma}

\subsection{Common orientational couplings}
\label{app:gamma_P2P4P6}

\begin{figure}[!tbp]
\centering
\setlength{\tabcolsep}{2pt}
\renewcommand{\arraystretch}{1.0}
\begin{tabular}{ccc}
\includegraphics[width=0.33\textwidth]{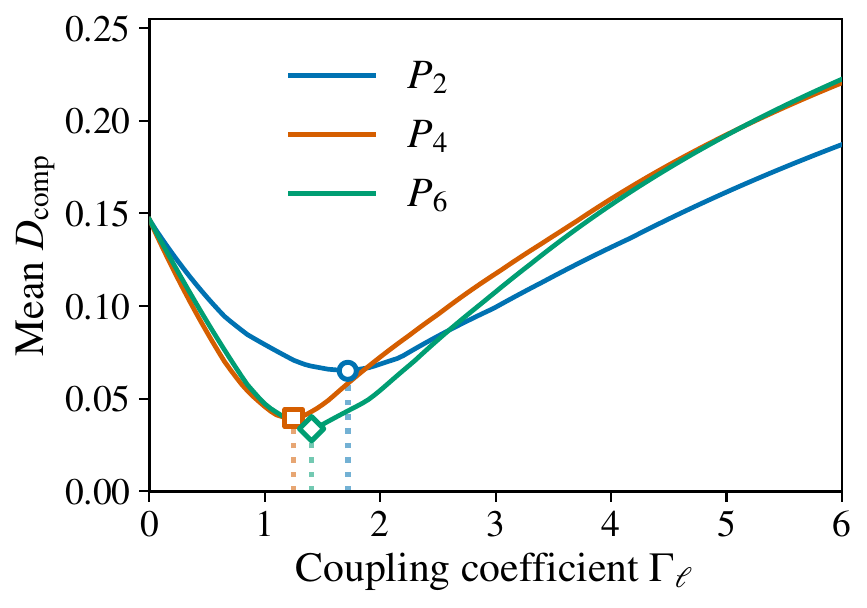} &
\includegraphics[width=0.33\textwidth]{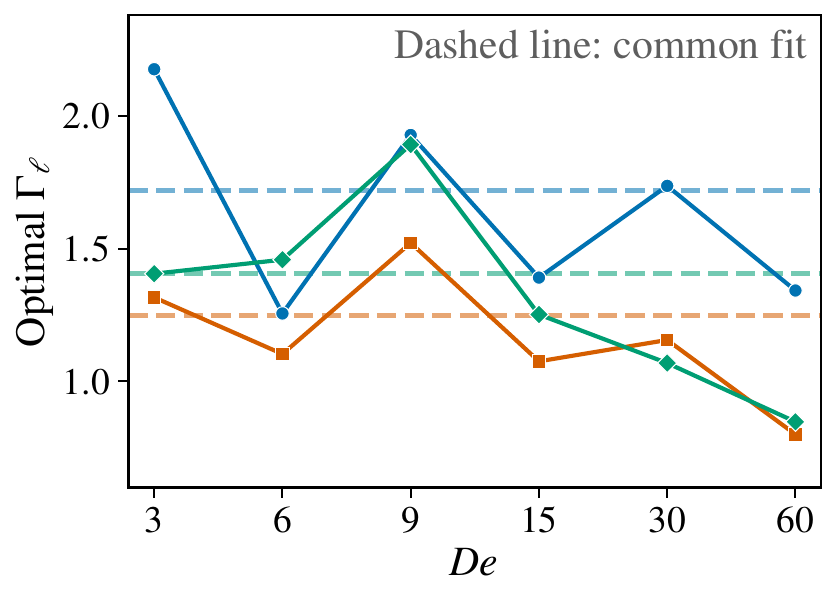} &
\includegraphics[width=0.33\textwidth]{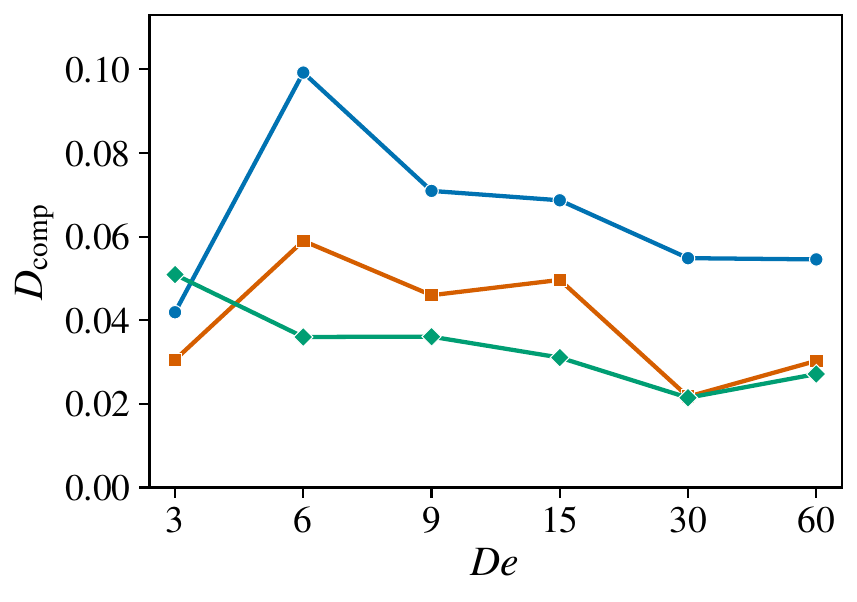} \\
(a) & (b) & (c)
\end{tabular}
\caption{Calibration diagnostics for the GO-polySTRAND couplings based on the Kuhn-segment moments $P_2$ (blue), $P_4$ (vermilion), and $P_6$ (green). All fits use the same $60\leq n_d\leq150$, $X_c\leq0.05$ domain ensemble and six equally weighted Deborah numbers. (a) Mean total-variation composition distance versus the common coupling coefficient $\Gamma_\ell$; open symbols mark the calibrated minima. (b) Independently optimized coefficients at each $De$ (symbols and solid lines); matching dashed horizontal lines mark the common coefficients. (c) Composition distances at each $De$ obtained with the common coefficients only; independently optimized and leave-one-$De$-out values are not shown.}
\label{fig:app_polystrand_gamma}
\end{figure}

The single-parameter GO-polySTRAND couplings based on $P_{2,K,b}^{\mathrm{melt}}$, $P_{4,K,b}^{\mathrm{melt}}$, and $P_{6,K,b}^{\mathrm{melt}}$ were calibrated against the same observations in the early-domain ($60\leq n_d\leq150$, $X_c\leq0.05$) by minimizing the equal distance between the mean composition of the total-variation $De$ defined in Eq.~\eqref{eq:fic_higher_fit_objective}. Figure~\ref{fig:app_polystrand_gamma} compares their calibration objectives and flow-resolved diagnostics.

The common-coefficient optima are $\Gamma_2=1.7190$, $\Gamma_4=1.2494$, and $\Gamma_6=1.4054$ [Fig.~\ref{fig:app_polystrand_gamma}(a)]. The independently optimized coefficients at each $De$ [Fig.~\ref{fig:app_polystrand_gamma}(b)] diagnose the limitations of transferring a single coefficient across all flow strengths; they are not interpreted as flow-dependent material parameters. With the common coefficients, the mean composition distances are $0.06502$, $0.03953$, and $0.03378$ for $P_2$, $P_4$, and $P_6$, respectively [Fig.~\ref{fig:app_polystrand_gamma}(c)]. The $P_6$ coupling gives the lowest average discrepancy, although $P_4$ performs better at $De=3$. Separate leave-one-$De$-out calibrations give mean hold-out distances of $0.07179$, $0.04566$, and $0.03673$, respectively.

\subsection{Molecular-weight-dependent coupling}
\label{app:polystrand_M5}
The molecular-weight-dependent extension retains the original $P_2$ coupling while fitting four independent coefficients, with $\Gamma_5=\Gamma_4$ for the sparsely represented shortest-chain population. All five populations remain in the GO normalization and composition distance. The coefficients were fitted across the same six flow conditions and domain observations used for the common-coupling models.

\clearpage

\noindent The regularized fit minimizes Eq.~\eqref{eq:polystrand_M5_objective}, with $\lambda=0.01$ and $\Gamma_{\mathrm{common}}=1.7190364$. The constraint $\Gamma_5=\Gamma_4$ is enforced during optimization, so the fourth independent coefficient contributes twice to the penalty of regularization. The fitted coefficients were restricted to $0\leq\Gamma_b\leq6$. Table~\ref{tab:sm_M5_coefficients} reports regularized and non-regularized fits, the latter obtained by setting $\lambda=0$.

The local Jacobian $J$ contains derivatives of the predicted five-bin compositions at each of the six $De$ values with respect to the four independently adjustable coefficients. Its condition number, $\kappa(J)=\sigma_{\max}(J)/\sigma_{\min}(J)$, where $\sigma_{\max}$ and $\sigma_{\min}$ are the largest and smallest
singular values of $J$, characterizes the sensitivity of local conditioning of the parameter fit and does not represent statistical uncertainty.

\begin{table*}[!t]
\centering
\caption{Fitted GO-polySTRAND orientation-coupling coefficients
and mean composition distances for the early-domain ensemble
($60\leq n_d\leq150$, $X_c\leq5\%$).
Molecular-weight populations are ordered from longest to shortest.
The constraint $\Gamma_5=\Gamma_4$ applies to both four-parameter
models. The Jacobian condition number $\kappa(J)$ characterizes
local parameter sensitivity.}
\label{tab:sm_M5_coefficients}

\vspace{0.2cm}
\small
\setlength{\tabcolsep}{6pt}
\renewcommand{\arraystretch}{1.35}

\begin{tabular}{|l|c|c|c|c|c|c|c|}
\hline
\textbf{Model}
& $\boldsymbol{\Gamma_1}$
& $\boldsymbol{\Gamma_2}$
& $\boldsymbol{\Gamma_3}$
& $\boldsymbol{\Gamma_4}$
& $\boldsymbol{\Gamma_5}$
& $\boldsymbol{\langle D_{\mathrm{comp}}\rangle_{De}}$
& $\boldsymbol{\kappa(J)}$ \\
\hline
Common $\Gamma$
& 1.7190 & 1.7190 & 1.7190 & 1.7190 & 1.7190
& 0.06502 & -- \\
\hline
Four-parameter, regularized
& 1.5457 & 1.5097 & 1.4727 & 1.5002 & 1.5002
& 0.02477 & 75.12 \\
\hline
Four-parameter, unregularized
& 1.3728 & 1.3256 & 1.2833 & 1.3040 & 1.3040
& 0.02440 & 71.83 \\
\hline
\end{tabular}
\end{table*}
\noindent The regularized extension reduces the mean composition distance of all data from $0.06502$ to $0.02477$. The similar composition errors but different coefficients obtained without regularization indicate the sensitivity of the fitted parameter values to the regularization constraint. These coefficients should not be interpreted as independently measured free-energy parameters.

Transferability was evaluated by excluding one Deborah number at a time, fitting the coefficients using the remaining five conditions, and evaluating the excluded condition. For the molecular-weight-dependent model, the common-coupling reference was also recalibrated within each training fold. Table~\ref{tab:sm_M5_transfer} compares the hold out composition distances for all four formulations.

\begin{table*}[!t]
\centering
\caption{Leave-one-$De$-out total-variation composition
distances for the common $P_2$, $P_4$, and $P_6$ couplings
and the regularized molecular-weight-dependent $P_2$
extension. All coefficients were recalibrated using only
the five training conditions in each fold.}
\label{tab:sm_M5_transfer}

\vspace{0.2cm}
\small
\setlength{\tabcolsep}{12pt}
\renewcommand{\arraystretch}{1.35}

\begin{tabular}{|c|c|c|c|c|}
\hline
\textbf{Excluded $De$}
& \textbf{Common $P_2$}
& \textbf{Common $P_4$}
& \textbf{Common $P_6$}
& \textbf{Bin-dependent $P_2$} \\
\hline
3  & 0.07344 & 0.05066 & 0.06632 & 0.05162 \\
\hline
6  & 0.09988 & 0.05899 & 0.03600 & 0.05552 \\
\hline
9  & 0.07804 & 0.05341 & 0.03841 & 0.03313 \\
\hline
15 & 0.06943 & 0.05256 & 0.03107 & 0.03338 \\
\hline
30 & 0.05485 & 0.02475 & 0.02147 & 0.01982 \\
\hline
60 & 0.05509 & 0.03362 & 0.02713 & 0.03118 \\
\hline
\textbf{Mean}
& \textbf{0.07179}
& \textbf{0.04566}
& \textbf{0.03673}
& \textbf{0.03744} \\
\hline
\end{tabular}
\end{table*}

Both higher-order couplings and the molecular-weight-dependent extension improve transfer relative to the original common-$P_2$ formulation. The single-parameter $P_6$ model gives a slightly lower mean holdout distance than the four-parameter extension, although the difference is small. These tests assess transfer across available flow conditions rather than independent experimental validation.

\clearpage

\bibliographystyle{unsrt}
\bibliography{refs}

\end{document}